\documentclass[11pt,letterpaper]{article}
\usepackage[top=.98in,bottom=.93in,left=1.05in,right=1.05in,headheight=15pt,headsep=17pt]{geometry}
\usepackage{amsmath,amssymb,amsthm,mathtools,booktabs,array,microtype}
\usepackage{xcolor,fancyhdr}
\usepackage{xcolor}
\definecolor{linkblue}{RGB}{23, 86, 155}  
\definecolor{citegreen}{RGB}{16, 115, 85}  
\definecolor{urlblue}{RGB}{45, 110, 180}   
\usepackage[
    colorlinks=true,
    linkcolor=linkblue,
    citecolor=citegreen,
    urlcolor=urlblue
]{hyperref}
\newcommand{\C}{\mathbb C}
\newcommand{\F}{\mathbb F}
\newcommand{\E}{\mathbb E}
\newcommand{\Sym}{\operatorname{Sym}}
\newcommand{\tr}{\operatorname{tr}}
\newcommand{\Span}{\operatorname{span}}
\newcommand{\ket}[1]{\lvert #1\rangle}
\newcommand{\ind}{\mathbf 1}
\newcommand{\dt}{\partial_t}

\usepackage{tikz}
\usetikzlibrary{arrows.meta,calc}
\definecolor{ink}{HTML}{25272B}
\definecolor{muted}{HTML}{545A62}
\definecolor{figBlue}{HTML}{586DA1}
\definecolor{figGreen}{HTML}{80B19B}
\definecolor{figBlueText}{HTML}{3F507E}
\definecolor{figGreenText}{HTML}{386955}
\definecolor{figGreenLine}{HTML}{608F7C}
\definecolor{figBlueTint}{HTML}{EBEFF8}
\definecolor{figGreenTint}{HTML}{E8F3EE}
\definecolor{figHighlight}{HTML}{F3F4FB}
\newtheorem{theorem}{Theorem}
\newtheorem{corollary}[theorem]{Corollary}
\newtheorem{lemma}[theorem]{Lemma}
\newtheorem{proposition}[theorem]{Proposition}
\newcommand{\cost}{\mathcal C}
\newcommand{\Stab}{\operatorname{Stab}}
\newcommand{\figtext}[1]{\refstepcounter{figure}\par\smallskip
\noindent\begin{minipage}{\linewidth}\small\textbf{Figure~\thefigure.}\enspace #1\end{minipage}}
\newenvironment{diagram}{\par\medskip\noindent\begin{minipage}{\linewidth}\centering}{\end{minipage}\par\medskip}
\newcommand{\paneltitle}[1]{{\sffamily\small\bfseries\color{ink}#1}}
\numberwithin{equation}{section}
\title{Recursive Stabilizer Decompositions for Faster
Classical Simulation of Quantum Circuits}
\author{Ziao Tang\textsuperscript{1}, Chengkai Zhu\textsuperscript{2},
Ge Bai\textsuperscript{1,}\thanks{\href{mailto:gebai@hkust-gz.edu.cn}{gebai@hkust-gz.edu.cn}},
and Xin Wang\textsuperscript{1,2}\thanks{\href{mailto:felixxinwang@hkust-gz.edu.cn}{felixxinwang@hkust-gz.edu.cn}}}
\newcommand{\affiliations}{%
  \textsuperscript{1}The Hong Kong University of Science and Technology (Guangzhou), Guangdong 511453, China\\
  \textsuperscript{2}QudeLeap Research, Guangzhou 510220, China}
\date{}
\makeatletter
\renewcommand{\maketitle}{%
  \thispagestyle{plain}%
  \vspace*{-39pt}%
  \begingroup
  \renewcommand{\thefootnote}{\@fnsymbol\c@footnote}%
  \centering
  {\Large\bfseries\@title\par}
  \vspace{7pt}
  {\large\@author\par}
  \vspace{5pt}
  {\small\affiliations\par}
  \@thanks
  \endgroup
  \setcounter{footnote}{0}}
\makeatother
\renewenvironment{abstract}{\par\medskip\begingroup\small
  \ifdefined\pdftexversion
    \fontsize{9.5}{11.2}\selectfont
  \else
    \fontsize{9.8}{11.6}\selectfont
  \fi
  \noindent\textbf{Abstract.}\enspace\ignorespaces}{\par\endgroup}
\begin{document}
\maketitle

\begin{abstract}
Magic states are a fundamental resource for fault-tolerant quantum computation, and their stabilizer rank plays a central role in determining the efficiency of classical simulation of quantum circuits. In this work, we develop recursive stabilizer decompositions that yield improved upper bounds on the exact stabilizer rank of qubit and qutrit magic states. In particular, we construct a common set of $O(2^{(0.39-\delta)n})$ stabilizer states whose span contains the entire symmetric subspace of $n$ qubits, for some constant $\delta>0$. This improves the upper bound on the generic qubit stabilizer-rank exponent from $1/2$ to below $0.39$, surpassing even the previous bound of $(\log_2 3)/4\approx 0.3962$ for the qubit $T$ state. For the qutrit $T$ state, we further improve the upper bound on the base-three exponent from $1/2$ to below $0.471$. Our approach exploits polynomial interpolation for qubits and Fourier analysis of ternary carries for qutrits. Furthermore, we establish deterministic polynomial-space algorithms for computing exact amplitudes of Clifford+$T$ circuits with the corresponding exponential rates in the number of $T$ gates. For qubit circuits, our algorithm computes the entire amplitude polynomial in a shared phase parameter in a single run.
\end{abstract}

\par\medskip
\begingroup
\footnotesize\noindent\textbf{AI use statement.}\enspace
ChatGPT (5.6 and 6--6.3) was used during the investigation of this problem. With AI assistance, the authors revised the prose and presentation to improve readability. The authors take full responsibility for the final text.\par
\endgroup
\vspace{-6pt}

\begingroup
\setlength{\abovedisplayskip}{5pt plus 1pt minus 2pt}
\setlength{\belowdisplayskip}{5pt plus 1pt minus 2pt}
\setlength{\belowdisplayshortskip}{4pt plus 1pt minus 1pt}
\section{Introduction}\label{sec:intro}

\subsection{Stabilizer rank and common spanning sets}
\label{sec:background}

Magic states are a fundamental resource for fault-tolerant quantum
computation. While Clifford circuits admit efficient classical
simulation, the addition of a non-Clifford gate such as the $T$ gate
enables universal quantum computation. Understanding how the
complexity of classical simulation scales with the non-Clifford
resources of a quantum circuit is a central problem in quantum
information science.

The \emph{stabilizer rank} provides a quantitative connection between
the nonstabilizerness of quantum states and the cost of classical
simulation~\cite{bss,bg}. Through magic-state injection, a
Clifford+$T$ circuit with $n$ $T$ gates can be implemented using
stabilizer operations and $n$ copies of the magic state
$T_2=(\ket{0}+e^{i\pi/4}\ket{1})/\sqrt{2}$.
A decomposition of $T_2^{\otimes n}$ into $r$ stabilizer states
thus reduces the computation of a circuit amplitude to the
evaluation of $r$ efficiently computable stabilizer amplitudes.
The minimum number of terms defines the
stabilizer rank of $T_2^{\otimes n}$.

More generally, let $\Stab_p(n)$ denote a set containing one
representative of each stabilizer ray on $n$ qudits of local
dimension $p\in\{2,3\}$. For a nonzero state
$\psi\in(\C^p)^{\otimes n}$, its exact stabilizer rank is defined as
\[
 \chi_p(\psi)
 =\min\{|S|:S\subseteq\Stab_p(n),\ \psi\in\Span S\}.
\]
Of particular interest is the asymptotic growth of the stabilizer
rank under tensor powers. For a single-qudit state $w\in\C^p$,
we define the corresponding stabilizer-rank exponent as
\[
 \gamma_p(w)
 =\lim_{n\to\infty}
 \frac{1}{n}\log_p\chi_p(w^{\otimes n}),
\]
where the limit exists by submultiplicativity. 

\paragraph{From specific magic states to generic qubit states.}
A major line of research has focused on the stabilizer rank of
the qubit $T$ state. Bravyi, Smith, and Smolin~\cite{bss}
constructed a seven-term stabilizer decomposition of
$T_2^{\otimes 6}$, yielding
$\gamma_2(T_2)\le(\log_2 7)/6\approx0.4679$.
Subsequently, Qassim, Pashayan, and Gosset~\cite{qpg} exploited
the structure of magic cat states to obtain the improved bound
\[
 \gamma_2(T_2)\le\frac{\log_2 3}{4}\approx0.3962.
\]
A key feature of their construction is that contracting a six-qubit
magic cat state with an existing decomposition introduces four
additional qubits while increasing the number of stabilizer terms
by a factor of at most three.

These constructions exploit the particular structure of the
target magic state. It is therefore natural to ask to what extent
such efficient decompositions can be achieved independently of
the target state. In particular, can a common set of stabilizer
states efficiently represent the tensor powers of \emph{all}
single-qubit states, with only the expansion coefficients depending
on the input state?

Since the states $w^{\otimes n}$ span the entire symmetric subspace
$\Sym^n(\C^2)$ as $w$ ranges over $\C^2$, this question amounts to
determining the minimum number of stabilizer states whose span
contains $\Sym^n(\C^2)$. We denote this quantity by
\[
 \kappa_n
 =\min\{|S|:S\subseteq\Stab_2(n),\
              \Sym^n(\C^2)\subseteq\Span S\},
\]
and define its asymptotic exponent as
\[
 \Gamma_2
 =\lim_{n\to\infty}\frac{1}{n}\log_2\kappa_n.
\]
And by construction,
$\gamma_2(w)\le\Gamma_2$ for every single-qubit state $w$.

This uniform formulation admits a useful interpretation in terms
of the stabilizer rank of a generic qubit state. Lovitz and
Steffan~\cite{ls} showed that, for any fixed $n$,
\[
 \chi_2(w^{\otimes n})=\kappa_n
\]
for all but finitely many single-qubit rays $w$. Accordingly,
$\kappa_n$ is referred to as the \emph{generic stabilizer rank}.
Indeed, any stabilizer span that does not contain $\Sym^n(\C^2)$
admits a vanishing linear functional whose evaluation on
$w^{\otimes n}$ is a nonzero homogeneous polynomial in the two
amplitudes of $w$. Such a polynomial has only finitely many
projective zeros, and there are only finitely many stabilizer
spans at fixed $n$.

Qassim et al.~\cite{qpg} established a uniform upper bound of
$O(2^{n/2})$ on the stabilizer rank of $w_\theta^{\otimes n}$
for all equatorial states
$w_\theta=(\ket{0}+e^{i\theta}\ket{1})/\sqrt{2}$.
Together with the genericity result of Lovitz and
Steffan~\cite{ls}, this implies
\[
 \kappa_n=O(2^{n/2}),\qquad \Gamma_2\le\frac12.
\]
The sharper bound for the $T$ state, however, does not directly
extend to generic qubit states, since the $T$ state may belong
to the exceptional set. This raises the question of whether a
common spanning set for the entire symmetric subspace can achieve
an asymptotic exponent comparable to that obtained for the
$T$ state.

\paragraph{Lower bounds and asymptotic growth.}
Establishing lower bounds on stabilizer rank has been a
longstanding challenge. In contrast to upper bounds, a lower
bound for a single state immediately yields a lower bound on
the generic stabilizer rank. In particular,
$\chi_2(T_2^{\otimes n})\le\kappa_n$.

Bravyi, Smith, and Smolin~\cite{bss} proved an $\Omega(\sqrt{n})$
lower bound on $\chi_2(T_2^{\otimes n})$, which was subsequently
improved to $\Omega(n)$ by Peleg, Shpilka, and Volk~\cite{psv}.
Mehraban and Tahmasbi~\cite{mt} obtained a nearly quadratic lower
bound even for approximate stabilizer rank at constant error.
More recently, Sinha and Lovitz~\cite{sl} established an
$\Omega(n^2/\log n)$ lower bound on the approximate stabilizer
rank of tensor powers of any fixed pure nonstabilizer qubit state.
Despite these advances, whether the stabilizer rank of
$T_2^{\otimes n}$ grows exponentially with $n$ remained open.

Recent breakthroughs in tensor geometry have resolved this
question. By exploiting spectral points in the asymptotic
spectrum of tensors, Liu and Zhou~\cite{lz} established the
exponential lower bound
$\chi_2(T_2^{\otimes n})\ge 2^{n/384}$.
Ryan~\cite{ryan} further established exponential lower bounds
for tensor powers of any fixed pure nonstabilizer state on
finitely many qubits. Under the semidirect-sum inequality and
the rectangular matrix multiplication result stated as
Theorems~B and~C in Ref.~\cite{lz}, Proposition~A.1 therein
yields the stronger bound
\[
 2^{0.0656n}\le\chi_2(T_2^{\otimes n})\le\kappa_n,
\]
which implies
\[
 0.0656\le\gamma_2(T_2)\le\Gamma_2.
\]
Exponential lower bounds have also been obtained for the
approximate stabilizer rank of $T_2^{\otimes n}$ at any fixed
Euclidean error strictly less than one, through recent advances
in planar tensor comparison~\cite{ld,lzapprox,lrplanar}.

With the exponential growth of stabilizer rank now established
for nonstabilizer qubit states, a fundamental question is to
determine its precise asymptotic growth rate. A substantial gap
remains between the known upper and lower bounds on both
$\gamma_2(T_2)$ and $\Gamma_2$. Moreover, it remains unknown
whether the special structure of the $T$ state leads to a
strictly smaller asymptotic exponent than that of a generic
qubit state.

\paragraph{Beyond qubits.}
The asymptotic behavior of stabilizer rank in higher dimensions
is considerably less understood. For the qutrit magic state
\[
 T_3=\frac{1}{\sqrt{3}}
 \left(\ket{0}+\zeta\ket{1}+\zeta^{-1}\ket{2}\right),
 \qquad \zeta=e^{2\pi i/9},
\]
a three-term stabilizer decomposition of two copies yields
$\gamma_3(T_3)\le 1/2$ in base three~\cite{ks,lr}.
An exponential lower bound has recently been reported under
assumptions on tensor spectra and the Zariski density of
postselected circuits~\cite{raj}. Developing efficient stabilizer
decompositions beyond qubits is of particular interest for
understanding how the underlying algebraic structure of magic
states affects the complexity of classical simulation.

\subsection{Main results}
In this work, we develop a recursive approach to stabilizer
decompositions and establish improved upper bounds on the
asymptotic stabilizer-rank exponents of both qubit and qutrit
magic states. A key ingredient of our approach is to retain
smaller tensor powers in intermediate decompositions, allowing
them to be combined with the remaining inputs and decomposed
jointly. This flexibility enables us to exploit the algebraic
structure of magic states across different block sizes.

\begin{theorem}[Generic qubit powers]\label{main:q}
For every integer $n\ge1$, a randomized algorithm returns a list
of $D_n$ stabilizers spanning a space containing $\Sym^n(\C^2)$ on every
run. For absolute constants $C_2,\delta>0$,
$\kappa_n\le\E D_n\le C_2\,2^{(0.39-\delta)n}$. Hence $\Gamma_2<0.39$.
\end{theorem}

We can specialize the coefficients in Theorem~\ref{main:q} without changing the list.

\begin{corollary}[Equatorial magic state]\label{cor:t2}
For $T_2=(\ket0+e^{i\pi/4}\ket1)/\sqrt2$,
$\gamma_2(T_2)\le\Gamma_2<0.39$.
\end{corollary}

For qutrits put $\zeta=e^{2\pi i/9}$, $\omega=\zeta^3$ and
$T_3=(\ket0+\zeta\ket1+\zeta^{-1}\ket2)/\sqrt3$.
We improve on the two-copy bound by treating many pairs jointly.

\begin{theorem}[Qutrit magic state]\label{main:t}
There exist a constant $C_3>0$ and a randomized algorithm that, on
every input $n\ge1$, returns an exact stabilizer decomposition of
$T_3^{\otimes n}$ on every run. Its length $D_n$ satisfies
$\chi_3(T_3^{\otimes n})\le\E D_n\le C_3(1.6777)^n$.
In particular $\gamma_3(T_3)\le\log_3(1.6777)<0.471$.
\end{theorem}

\begin{center}
\small
\begin{tabular}{@{}lccc@{}}
\toprule
Quantity & Logarithm base & Earlier upper bound & This work\\
\midrule
Generic qubits $\Gamma_2$ & 2 & $1/2$ \cite{ls} & $<0.390$\\
Equatorial $\gamma_2(T_2)$ & 2 & $(\log_2 3)/4\simeq0.39624$ \cite{qpg} & $<0.390$\\
Qutrit $\gamma_3(T_3)$ & 3 & $1/2$ \cite{ks,lr} & $<0.471$\\
\bottomrule
\end{tabular}
\end{center}
Lengths include repeats and zero terms. Some realization attains at most the mean.

A time bound must also account for generating the list and
evaluating each term~\cite{ks}. Corollary~\ref{cor:amplitude} gives deterministic
polynomial-space algorithms for a specified amplitude of a Clifford
circuit with $t$ uses of a common qubit phase gate or the qutrit $T$ gate.
The respective bit costs are $2^{\Gamma_2 t+o(t)}$ and
$3^{\gamma_3(T_3)t+o(t)}$ up to polynomial factors in the input
length. The qubit algorithm returns the full amplitude polynomial.

\subsection{Overview of the techniques}
\label{sec:strategy}

The central idea of our approach is to exploit the recursive
structure of stabilizer decompositions. Instead of fully decomposing
each block of magic states independently, we retain a subset of
the input states in each term and decompose them jointly with the
remaining inputs. This flexibility allows us to optimize the overall
cost of the decomposition across different block sizes. To illustrate the idea, we establish a five-copy identity for
an arbitrary qubit state $w$ of the form
\[
 w^{\otimes 5}=\sum_{j=1}^{3}c_j(w)L_jw,
\]
where the $L_j$ are fixed Clifford encodings independent of $w$,
and the coefficients $c_j(w)$ are homogeneous polynomials of
degree four in the amplitudes of $w$. Each term retains one copy
of the original state, which can be combined with the remaining
$n-1$ copies. Applying the three Clifford encodings to a common
spanning set for $\Sym^n(\C^2)$ thus yields
\[
 \kappa_{n+4}\le 3\kappa_n \qquad (n\ge1).
\]
Consequently, $\Gamma_2\le(\log_2 3)/4$. Remarkably, this simple
construction, valid for every qubit state, already matches the
previous upper bound obtained specifically for the $T$ state
~\cite{qpg}.

To further improve the exponent, we exploit the trade-off between
the number of terms in a decomposition and the cost of expanding
the nonstabilizer resources retained in each term. In particular,
a decomposition with more terms can yield a smaller asymptotic
exponent if sufficiently many of these terms admit more efficient
subsequent decompositions. We formalize this observation by
assigning an exponential cost to each type of resource, providing
a unified framework for analyzing recursive stabilizer
decompositions.

For qubits, we exploit the polynomial structure of tensor powers
to reconstruct arbitrary symmetric states from expansions around
a collection of states with low stabilizer-rank exponents.
By combining interpolation over Clifford orbits with Boolean
polynomial interpolation, we simultaneously fix a large number
of qubits to such states and reuse a common stabilizer spanning
set across different derivative orders.
For qutrits, we exploit the Fourier expansion of ternary carries
to convert multiple pairs of $T_3$ states into auxiliary states
that admit more efficient joint stabilizer decompositions.
The latter are constructed by exploiting the geometry of a
parabola over $\F_3$. Finally, we translate the resulting stabilizer-rank bounds into
deterministic polynomial-space algorithms for exact amplitude
computation. By finding optimal stabilizer decompositions
on slowly growing blocks, we preserve the asymptotic exponents
while incurring only subexponential overhead.

Section~\ref{sec:rec} develops the general framework for recursive
stabilizer decompositions. Sections~\ref{sec:geometry}
and~\ref{sec:carry} present our constructions for qubits and
qutrits, respectively. Section~\ref{sec:algorithm} establishes
the corresponding classical simulation algorithms.
We conclude in Section~\ref{sec:discussion} with a discussion
of open problems and future directions. Additional proofs and
computational verifications are provided in the appendices.



\section{Recursive stabilizer decompositions}\label{sec:rec}
\subsection{The five-copy recursion}\label{sec:five-recursion}
We compare two ways of using the identity constructed in
Section~\ref{sec:five}. Suppose there are three fixed Clifford encodings
$L_A,L_B,L_R$ such that for every qubit $w=u\ket0+v\ket1$
there are coefficients $c_i(w)$ satisfying
\begin{equation}\label{eq:five-rule}
 w^{\otimes5}=\sum_{i\in\{A,B,R\}} c_i(w)L_iw .
\end{equation}
Up to normalization, each $L_i$ appends four stabilizer ancillas
and applies a Clifford circuit. The output $L_iw$ need not be a
stabilizer. Expanding $L_iw=uL_i\ket0+vL_i\ket1$ gives six stabilizers
up to scale. This common list is optimal since
$\dim\Sym^5(\C^2)=6$. Yet repetition on disjoint blocks gives
$\kappa_{5t}\le6^t$, with exponent bound $(\log_2 6)/5\approx0.5170$,
weaker than $1/2$.

Each block incurs a factor of two because we expand the input to
$L_i$ separately. To avoid this, take a common list of length $\ell$
for $n\ge1$ copies and write
\[
 w^{\otimes n}=\sum_{j=1}^\ell a_j(w)s_j .
\]
To add four copies, apply \eqref{eq:five-rule} to the first five
factors of $w^{\otimes(n+4)}$. Writing $I$ for the identity on the
remaining $n-1$ qubits, we obtain
\[
\begin{aligned}
 w^{\otimes(n+4)}
   &= w^{\otimes5}\otimes w^{\otimes(n-1)}\\
   &= \sum_i c_i(w)\,(L_iw)\otimes w^{\otimes(n-1)}\\
   &= \sum_i c_i(w)\,(L_i\otimes I)
        \underbrace{\bigl(w\otimes w^{\otimes(n-1)}\bigr)}
                   _{\text{the original }n\text{ copies}} .
\end{aligned}
\]
The input to $L_i$ and the untouched copies form exactly $w^{\otimes n}$.
Substituting its decomposition gives
\[
 w^{\otimes(n+4)}
 =\sum_{j=1}^\ell\sum_i a_j(w)c_i(w)
     \underbrace{(L_i\otimes I)s_j}_{\text{one list member}} .
\]
Each $s_j$ gives three new list members. Even if its first qubit is
entangled with the others, each output is a Clifford image of $s_j$
and four stabilizer ancillas, hence a stabilizer up to scale.
Only the coefficients depend on $w$.

\begin{diagram}
\begin{tikzpicture}[x=1cm,y=-1cm,>=Stealth,
  every node/.style={inner sep=1pt,text=ink},
  encarrow/.style={draw=figBlue,line width=.78pt,-{Stealth[length=4.2pt]}},
  factor/.style={text=figGreenText,font=\small,above=2.5pt},
  state/.style={text height=2.25ex,text depth=.81ex},
  reused/.style={state,fill=figBlueTint,text=figBlueText,rounded corners=2pt,
     inner xsep=3.5pt,minimum height=6.3mm}]
\foreach \x/\w in {.94/n,5.73/n+4,12.66/n+8}{
  \node at (\x,0) {\paneltitle{$\w$ qubits}};
}
\draw[muted!40] (.04,.35)--(15.20,.35);

\node at (.94,2.25) {$s_j$};
\node[reused,fill=figBlue!15] (selected) at (5.73,2.25) {$(L_B\otimes I)s_j$};
\foreach \i/\y in {A/1.11,R/3.39}{
  \node[state] at (5.73,\y) {$(L_\i\otimes I)s_j$};
  \foreach \d in {-.225,0,.225}{
    \draw[muted!66,line width=.49pt] (7.05,\y)
      .. controls (7.36,\y) and (7.37,\y+\d) .. (7.71,\y+\d);
    \fill[muted!82] (7.71,\y+\d) circle (1.08pt);
  }
}

\foreach \i/\y in {A/1.11,B/2.25,R/3.39}{
  \draw[encarrow] (1.29,2.25) .. controls (2.06,2.25) and (2.05,\y) ..
      (2.86,\y) -- (4.29,\y);
  \node[factor] at (3.36,\y) {$\times c_\i(w)$};
  \draw[encarrow] (selected.east) .. controls (8.10,2.25) and (8.08,\y) ..
      (8.90,\y) -- (10.41,\y);
  \node[factor] at (9.46,\y) {$\times c_\i(w)$};
  \node[state,anchor=east] at (12.34,\y) {$(L_\i\otimes I')$};
  \node[reused,anchor=west] at (12.39,\y) {$(L_B\otimes I)s_j$};
}
\end{tikzpicture}
\figtext{\label{fig:types}Two steps from $s_j$ give nine terms. The three shown in full reuse the highlighted state.
Gray dots mark the other six.
The path $B\to A$ has coefficient $a_j(w)c_B(w)c_A(w)$.
Here $I'$ acts on $n+3$ qubits.}
\end{diagram}

Each output becomes an input to the next step (Figure~\ref{fig:types}).
Starting from $\ket0,\ket1$, we pay the factor of two only once.
More generally, iteration gives
\[
 \kappa_{n+4}\le3\kappa_n,\qquad
 \kappa_{4t+s}\le3^t\kappa_s
 \quad (s\in\{1,2,3,4\},\ t\ge0).
\]
The four initial lengths are independent of $t$. Taking logarithms
and dividing by $4t+s$ gives $\Gamma_2\le(\log_2 3)/4\approx0.3962$.

\subsection{Construction of the five-copy identity}\label{sec:five}
Five-copy partial decompositions are known for the equatorial
state~\cite{kvv}. To find three encodings that work for every qubit,
we group the $32$ amplitudes of $w^{\otimes5}$ by Hamming weight.
At weights $1,2$ the target amplitudes are $u^3v$ times $u,v$,
respectively. At weights $3,4$ the same pair occurs with multiplier
$uv^3$. This suggests putting $u$ on every odd string and $v$ on
every even string. Call this encoding $L_A$. A second encoding $L_B$
uses signs to select the two multipliers.
\begin{center}
\renewcommand{\arraystretch}{1.2}
\begin{tabular}{@{}lcccccc@{}}
\toprule
Weight $j$&0&1&2&3&4&5\\ \midrule
Target &$u^5$&$u^4v$&$u^3v^2$&$u^2v^3$&$uv^4$&$v^5$\\
Amplitude of $L_Aw$ &$v$&$u$&$v$&$u$&$v$&$u$\\
Sign in $L_B$ relative to $L_A$ &$-$&$+$&$+$&$-$&$-$&$+$\\
Multiplier chosen by the sign &$uv^3$&$u^3v$&$u^3v$&
 $uv^3$&$uv^3$&$u^3v$\\
\bottomrule
\end{tabular}
\end{center}

Parity alone cannot separate weights one and three. The parity of
the number of pairs of ones gives $0,0,1,1,0,0$ across the six
columns. Adding the complemented parity gives $1,0,0,1,1,0$ modulo
two, exactly the pattern of minus signs in the table. For $z\in\F_2^5$
put $\pi(z)=1+\sum_i z_i$ and $Q(z)=\pi(z)+\sum_{i<j}z_i z_j$.
For a basis bit $e$ define
\[
 L_A\ket e=\sum_{\pi(z)=e}\ket z,\qquad
 L_B\ket e=\sum_{\pi(z)=e}(-1)^{Q(z)}\ket z .
\]
In $(L_A\pm L_B)w/2$ only the columns with the corresponding sign survive.

Applying the two multipliers in the table gives the correct interior
amplitudes. At weights zero and five we obtain $uv^4$ and $u^4v$,
respectively. Subtracting these from the target leaves
$(u^4-v^4)(u\ket{0^5}-v\ket{1^5})$. Define $L_Rw=u\ket{0^5}-v\ket{1^5}$.
Combining the three encodings gives
\begin{equation}\label{eq:five}
 w^{\otimes5}=(u^4-v^4)L_Rw+
     u^3v\,\frac{L_A+L_B}{2}w+uv^3\,\frac{L_A-L_B}{2}w .
\end{equation}
Thus $c_A=(u^3v+uv^3)/2$, $c_B=(u^3v-uv^3)/2$ and $c_R=u^4-v^4$.
These coefficients also work at $uv=0$.

\begin{proposition}[Five copies and the four-site extension]\label{prop:five}
We have $\kappa_5=6$ and $\kappa_{n+4}\le3\kappa_n$ for every
integer $n\ge1$. Consequently $\Gamma_2\le(\log_2 3)/4$.
\end{proposition}
\begin{proof}
Up to normalization, $L_A$ prepares four uniform bits and sets the
fifth by an affine reversible circuit so that $\pi(z)=e$.
The phase in $L_B$ uses only $Z$ and controlled-$Z$ gates up to a
global sign. For $L_R$, four controlled-$X$ gates copy the basis
bit to four zero ancillas, and $Z$ acts on one output. All three
maps are therefore Clifford encodings. Applying the argument of
Section~\ref{sec:five-recursion} to \eqref{eq:five} proves the claims.
\end{proof}

\subsection{From partial expansions to recursive bounds}\label{sec:partial}
In the five-copy example each term adds four sites to a list member.
More generally, suppose that for every qubit $w$ we have
\[
 w^{\otimes m}=\sum_{i=1}^r c_i(w)L_i(w^{\otimes k}),
 \qquad 1\le k<m,
\]
with fixed Clifford encodings $L_i$. Applying each encoding to the first
$k$ sites of each member of a common list gives
$\kappa_{n+m-k}\le r\kappa_n$ for $n\ge k$. Iteration from widths
$k$ through $m-1$ gives $\Gamma_2\le(\log_2 r)/(m-k)$.
Thus any identity with $r<2^{b(m-k)}$ improves a bound $b$.
At $b=0.39$ the five-copy rule falls just short, since
$2^{4b}\approx2.95<3$.

The threshold above assigns the same cost to all $r$ terms. If the
numbers of retained copies differ, we can use a separate cost for each term. To quantify this saving,
fix a nonzero one-site vector $\psi$ and put
$\chi_n=\chi_p(\psi^{\otimes n})$ with $\chi_0=1$. Consider a
\emph{partial expansion}
\begin{equation}\label{eq:partial}
 \psi^{\otimes m}=\sum_{i=1}^r c_i L_i(\psi^{\otimes k_i}).
\end{equation}
Here $0\le k_i<m$ and each linear map $L_i$ takes stabilizers to
scalar multiples of stabilizers or zero, even when tensored with an
identity on arbitrary extra sites. Clifford encodings and postselection
on affine constraints have this property. A term with $k_i=0$ is
already a stabilizer up to scale.

For $n\ge m$, the $k_i$ retained copies in term $i$ of
\eqref{eq:partial} can be expanded together with the $n-m$ untouched
copies. Applying $L_i$ to that list gives
\[
 \chi_n\le\sum_{i=1}^r\chi_{n-m+k_i}.
\]
Choose $C$ so that $\chi_n\le Cx^n$ for $0\le n<m$. Substituting
this bound for the shorter powers and dividing by $Cx^n$ closes
the induction whenever
\begin{equation}\label{eq:single}
 \sum_{i=1}^r x^{-(m-k_i)}\le1,\qquad x\ge1 .
\end{equation}
Removing one additional copy from a term divides its contribution by $x$. The same proof gives $\kappa_n\le Cx^n$ when the
maps are fixed for every qubit and only the coefficients vary.

For the five-copy identity the sum in \eqref{eq:single} is $3x^{-4}$.
It equals one at $x=3^{1/4}$ and rises to $1.01745\ldots$ at
$x=2^{0.39}$. After $t$ steps the sum is $(3x^{-4})^t$, so the gap
grows with $t$ at the target rate. This suggests looking for identities
in which savings on some terms offset the cost of others.

\subsection{Recursive costs with multiple resources}\label{sec:weights}
We can also reduce the cost of a term by changing the type of state
it retains. For example, replacing two inputs of cost $x$ each by
one auxiliary state of cost $A<x^2$ multiplies the cost by $A/x^2$.
If $d$ such states admit a joint list of length at most $C A^d$,
we keep them together until the final expansion so that we pay
the factor $C$ only once.

Assign each resource type $i$ a trial cost $x_i\ge1$ per copy and
write $W(\mathbf n)=\prod_i x_i^{n_i}$ for the weight of a collection
with $n_i$ copies of type $i$. For an identity with input counts
$\mathbf n$ and remaining counts $\mathbf m_\alpha$ in term $\alpha$,
define the normalized cost
\begin{equation}\label{eq:cost}
 \cost(\mathbf n;\mathbf x)
  =\E\sum_\alpha\frac{W(\mathbf m_\alpha)}{W(\mathbf n)}
  =\E\sum_\alpha\prod_i x_i^{m_{\alpha i}-n_i}.
\end{equation}
The sum counts each term once per occurrence, regardless of its
coefficient. The expectation is over the choice of identity. A term
that replaces $j$ disjoint pairs by auxiliary states and adds one
input of cost $x$ contributes $x(A/x^2)^j$.

For the fixed identity \eqref{eq:partial}, the normalized cost
reduces to the sum in \eqref{eq:single}. With several resources, we must also specify how
the recursion ends. Appendix~\ref{app:principle} proves the two
criteria we use below.
\begin{itemize}
\item In the qutrit construction a nonnegative integer decreases at
each step. If the conditional expected sum of child weights never
exceeds the parent weight and each leaf costs at most a constant
times its weight, the same bound holds in expectation at the root.
\item In the qubit construction each term uses a bounded number of
shorter powers. Each width is at most a fixed fraction of the parent
width, and their sum is at most the parent width. An exponentially
small normalized cost absorbs polynomial overhead and yields a strict
improvement over the trial exponent.
\end{itemize}

The following table summarizes how we obtain such savings in the two constructions.
\begin{center}
\small
\begin{tabular}{@{}lll@{}}
\toprule
& Generic qubit powers & Qutrit $T_3$ powers\\ \midrule
Identity & Hermite interpolation & Fourier inversion\\
Operation & Fix selected sites & Remove selected phases\\
Auxiliary state & Face state & Ternary parabola\\
Quantity to bound & Sum over masks & Sum over characters and labels\\
\bottomrule
\end{tabular}
\end{center}
In the qutrit construction, individual characters can introduce
extra copies of $T_3$, so we must control the number of active sites
on every branch. We begin with the qubit construction, where the
challenge is to recover many Taylor coefficients from a single list.

\section{Generic qubits via polynomial interpolation}\label{sec:geometry}

\subsection{The interpolation viewpoint}
The five-copy construction matched six amplitudes by hand. At arbitrary
width we can arrange all $N+1$ amplitudes as coefficients of one curve,
\[
 \Psi_N(z)=(\ket0+z\ket1)^{\otimes N}
   =\sum_{j=0}^N z^j\underbrace{\sum_{|a|=j}\ket a}_{D_{N,j}} .
\]
The unnormalized Dicke vectors $D_{N,j}$ form a basis of the symmetric
subspace. Given decompositions at any $N+1$ distinct values of $z$,
we can invert a Vandermonde matrix to recover every $D_{N,j}$ on the
union of the lists. The extra factor $N+1$ is harmless for the exponent.
The real difficulty is finding enough values that are cheap to expand.

\subsection{The cost of direct interpolation at six Pauli rays}
There are only six single-qubit stabilizer rays. Hermite interpolation
lets us reuse a ray by supplying derivatives there. For example,
$\ket0$ gives the constant coefficient, and the first derivative there
gives the sum of all strings of weight one. More generally, choose a
representative $v$ of a ray and a linearly independent vector $u$.
The local coefficient at order $j$ is
\[
 [t^j](v+tu)^{\otimes N}
   =\sum_{\substack{S\subseteq\{1,\ldots,N\}\\ |S|=j}}
          \bigotimes_{i=1}^N \begin{cases}u&i\in S,\\v&i\notin S.\end{cases}
\]
We may choose $u$ to be a stabilizer. This also treats the ray at
infinity by using the reversed coordinate. At $r$ distinct rays, orders
through $d=\lceil(N+1)/r\rceil-1$ suffice, since a nonzero degree-$N$
binary form cannot have more than $N$ zeros counted with multiplicity.

For six rays, the direct list has $6\sum_{j=0}^d\binom Nj$ terms.
Its exponent $H_2(1/6)\simeq0.6500$ already exceeds the five-copy
rate. Here $H_2(x)=-x\log_2 x-(1-x)\log_2(1-x)$.
\begin{diagram}
\begin{tikzpicture}[x=1cm,y=1cm,>=Stealth,
    tick/.style={font=\footnotesize,text=muted,inner sep=2.5pt}]
\node[anchor=west] at (.02,3.85) {\paneltitle{Exponent $H_2(1/r)$}};
\foreach \y in {.3,.5,.7}{
  \draw[muted!22] (.86,{5.7*(\y-.25)})--(10.26,{5.7*(\y-.25)});
  \node[tick,anchor=east] at (.86,{5.7*(\y-.25)}) {$0\y$};
}
\draw[muted!70] (.86,3.34)--(.86,0)--(10.26,0);
\foreach \r in {4,6,...,20}{
  \draw[muted!65] ({.86+9.4*(\r-4)/16},0)--++(0,-.06);
  \node[tick,below] at ({.86+9.4*(\r-4)/16},-.06) {$\r$};
}
\node[font=\small,text=ink] at (5.56,-.76) {Number of rays $r$};
\draw[figGreenLine,densely dashed,semithick] (.86,.798)--(10.26,.798);
\node[above left,text=figGreenText,font=\footnotesize] at (10.27,.845) {Target $0.39$};
\draw[figBlue,line width=1.08pt] plot[domain=4:20,samples=129,variable=\t]
   ({.86+9.4*(\t-4)/16},{5.7*((ln(\t)-(\t-1)*ln(\t-1)/\t)/ln(2)-.25)});
\foreach \r/\h/\bg in {6/.6500224/figBlue,13/.39124356/white,14/.37123233/white}{
  \draw[muted!75,densely dotted] ({.86+9.4*(\r-4)/16},0)--++(0,{5.7*(\h-.25)});
  \filldraw[draw=figBlue,line width=.85pt,fill=\bg] ({.86+9.4*(\r-4)/16},{5.7*(\h-.25)}) circle (2.55pt);
}
\draw[muted!34] (10.85,-.3)--(10.85,3.6);
\node[anchor=west] at (11.26,3.27) {\paneltitle{Pauli rays}};
\node[anchor=west] at (11.26,1.69) {\paneltitle{If all rays cost one}};
\foreach \y/\r/\h/\col in {2.65/6/{0.6500}/figBlue,1.06/13/{0.3912}/white,.39/14/{0.3712}/white}{
  \filldraw[draw=figBlue,line width=.85pt,fill=\col] (11.53,\y) circle (2.55pt);
  \node[anchor=west,text=ink,font=\small] at (11.84,\y) {$r=\r$};
  \node[anchor=east,text=ink,font=\small] at (15.10,\y) {$\h$};
}
\end{tikzpicture}
\figtext{\label{fig:entropy}Direct enumeration of derivative supports.
The filled point uses the six Pauli rays. The open points assume that every product costs one term.
Under this assumption the exponent first falls below $0.39$ at $r=14$.}
\end{diagram}
At $13$ rays the exponent $0.39124\ldots$ still exceeds $0.39$.
At $14$ rays it falls to about $0.37123$. This calculation suggests
looking for eight more rays and accounting for their cost.

\subsection{Enlarging the set of interpolation points}\label{sec:orbits}
The eight Bloch directions $(\pm1,\pm1,\pm1)/\sqrt3$ form a single
Clifford orbit. Write $F$ for the all-positive direction. Any product
of $f$ states from this orbit is a local Clifford image of $F^{\otimes f}$.
It is therefore enough to obtain a bound for one state, even when the
eight rays occur in different proportions.

\begin{diagram}
\begin{tikzpicture}[x=1cm,y=1cm,>=Stealth]
\begin{scope}[shift={(2.68,0)},scale=2.35]
\def\pt#1#2#3{({.970296*(#1)-.241922*(#2)},{.113575*(#1)+.455526*(#2)+.882948*(#3)})}
\def\vertex#1#2#3{\pt{#1*.577350}{#2*.577350}{#3*.577350}}
\draw[fill=ink!2,draw=muted!62] (0,0) circle (1);
\draw[muted!42,densely dashed] (1,0) arc (0:180:1 and .469472);
\draw[muted!48] (-1,0) arc (180:360:1 and .469472);
\draw[figBlue!48,line width=.55pt] \pt{-1}{0}{0}--\pt{1}{0}{0}
 \pt{0}{-1}{0}--\pt{0}{1}{0} \pt{0}{0}{-1}--\pt{0}{0}{1};
\draw[muted!60,densely dashed] \vertex{1}{1}{-1}--\vertex{-1}{1}{-1}
 \vertex{1}{1}{-1}--\vertex{1}{-1}{-1} \vertex{1}{1}{-1}--\vertex{1}{1}{1};
\draw[muted!88,line width=.6pt]
 \vertex{1}{1}{1}--\vertex{-1}{1}{1}--\vertex{-1}{-1}{1}--\vertex{1}{-1}{1}--cycle
 \vertex{-1}{1}{1}--\vertex{-1}{1}{-1}--\vertex{-1}{-1}{-1}--\vertex{1}{-1}{-1}--\vertex{1}{-1}{1}
 \vertex{-1}{-1}{1}--\vertex{-1}{-1}{-1};
\foreach \a in {-1,1}{
 \foreach \b in {-1,1}{\foreach \c in {-1,1}{
   \node[fill=figGreen,draw=white,line width=.7pt,minimum size=7.5pt,inner sep=0pt]
      at \vertex{\a}{\b}{\c} {};}}
 \filldraw[fill=figBlue,draw=white,line width=.7pt] \pt{\a}{0}{0} circle[radius=.057];
 \filldraw[fill=figBlue,draw=white,line width=.7pt] \pt{0}{\a}{0} circle[radius=.057];
 \filldraw[fill=figBlue,draw=white,line width=.7pt] \pt{0}{0}{\a} circle[radius=.057];}
\draw[figGreen,thin,shorten <=5pt] \vertex{1}{1}{1}--(.89,.90)--(1.04,.90)
 node[right,text=figGreenText,font=\small] {$F$};
\end{scope}
\draw[muted!35] (6.26,-2.16)--(6.26,2.16);
\fill[figBlue] (6.98,1.79) circle[radius=3.55pt];
\node[anchor=west,text=figBlueText,font=\sffamily\small\bfseries] at (7.24,1.79) {Six Pauli rays};
\node[anchor=west,text=ink,font=\small] at (7.24,1.14) {Permutations of $(\pm1,0,0)$};
\node[anchor=west,text=ink,font=\small] at (7.24,.51) {One term for $f$ sites.};
\draw[muted!28] (6.89,0)--(14.42,0);
\fill[figGreen] (6.86,-.63) rectangle (7.10,-.39);
\node[anchor=west,text=figGreenText,font=\sffamily\small\bfseries] at (7.24,-.51) {Eight face rays};
\node[anchor=west,text=ink,font=\small] at (7.24,-1.14) {All sign choices in $(\pm1,\pm1,\pm1)/\sqrt3$};
\node[anchor=west,text=ink,font=\small] at (7.24,-1.79) {At most $C_F2^{0.37097 f}$ terms for $f$ sites.};
\end{tikzpicture}
\figtext{\label{fig:orbits}Two Clifford orbits on the Bloch sphere.
Circles mark the six Pauli directions. Squares mark the vertices
of an inscribed cube with $F$ at $(1,1,1)/\sqrt3$. Local Clifford rotations preserve each cost.}
\end{diagram}

To bound the cost of these additional rays, Appendix~\ref{sec:face} encodes a pair of face
qubits into a two-dimensional space containing three stabilizer rays.
An identity on sixteen encoded pairs can be reused to add fourteen
pairs for a factor of at most $1339$ in length. Thus the cost per
physical site in log units is at most
\[
 \frac{\log_2 1339}{28}<p_F,\qquad p_F=0.37097 .
\]
At a trial rate $b=0.39$, converting a moving qubit to a face state
saves $b-p_F$ bits of log cost. Converting it to a Pauli state saves $b$
bits. The large difference between these savings matters.

The difficulty is that one interpolation point may use only face sites.
At such a point the direct support expansion of an order-$j$ coefficient
would charge $\binom Nj C_F 2^{p_F(N-j)}$ terms if the displacement is
a stabilizer. At $j\simeq N/14$ this gives the exponent
\[
 H_2(1/14)+\tfrac{13}{14}p_F\simeq0.7157 .
\]
This estimate concerns one way of listing terms. It puts no lower
bound on the rank. It does reveal a difficulty with interpolation.
We add the lengths at the different nodes, so even a single expensive
node can determine the exponent.

We can reduce the largest cost by distributing the six Pauli and eight face positions
uniformly across samples. At Taylor order zero, the difference in
log cost relative to a budget of $bN$ would be
\[
 \begin{array}{lcl}
 \text{All face sites} &\quad & N(b-p_F)=0.01903\,N,\\
 \text{Three Pauli units per four face units} &&
 N(b-\tfrac47p_F)>0.178\,N .
 \end{array}
\]
The second arrangement leaves much more room for the derivatives.
We will build this mixture into every sample and then recover many
derivative supports together.

\subsection{Balancing the two Clifford orbits}\label{sec:schedule}
The target $w^{\otimes N}$ has the same input at every site, but the
intermediate evaluations need not have this symmetry. We split the
sites into registers and let the input in each register follow its
own curve. The curves agree at the target. At each sampling point
some registers are Pauli and the others are face states.

A two-point example explains how to reduce the degree while
preserving a chosen value. For a polynomial $f$ and a target $z_*\ne0$, set
\[
 g(z^2)=\tfrac12(1+z/z_*)f(z)+\tfrac12(1-z/z_*)f(-z).
\]
The right side is even. Thus $g$ has degree at most
$\lfloor(\deg f+1)/2\rfloor$ and $g(z_*^2)=f(z_*)$. Summing over
the two inverse images of $z^2$ reduces the degree. The linear weights
pick out the desired one at the target.

We use the same idea for the two Clifford orbits. For each Pauli ray,
choose a linear form vanishing on that ray. Their product has degree six.
The analogous polynomial for the face rays has degree eight.
Taking the fourth power of the first and the cube of the second gives
two forms of equal degree, since $6\cdot4=8\cdot3=24$. Their ratio
sends the Pauli orbit to zero and the face orbit to infinity.
Summing over the $24$ inverse images of this map reduces the degree of
an $m$-site power to about $m/24$. A scalar factor selects the desired
input from its fibre. Appendix~\ref{sec:trace} proves both assertions.

To interpolate at seven nodes, we prescribe at each Pauli node
a zero of order four and at each face node
a pole of order three. These orders let the inverse images vary in
ordinary Taylor series. The smallest positive counts giving equal
total orders are three zeros and four poles, since $3\cdot4=4\cdot3=12$.
Each register therefore visits seven nodes at degree cost twelve.

To construct the schedule, measure widths in units of $2U$. At the
first node use all three small registers for the Pauli sites. At the
other six nodes pair one small register with one large register in
all $3\cdot2=6$ possible ways. Every column then has the same cost.

\begin{diagram}
\begin{tikzpicture}[x=1cm,y=1cm]
\node[anchor=east] at (1.42,.54) {\paneltitle{Width}};
\foreach \j in {1,...,7}{
 \node[text=ink,font=\small] at ({1.32+.98*\j},.54) {$\j$};}
\foreach \i/\off/\h/\lab/\m in {1/0/1/2/{1,1,1,0,0,0,0},2/1/1/2/{1,0,0,1,1,0,0},3/2/1/2/{1,0,0,0,0,1,1},4/3/2/4/{0,1,0,1,0,1,0},5/5/2/4/{0,0,1,0,1,0,1}}{
 \node[anchor=east,text=ink,font=\small] at (1.42,{-.49*(\off+.5*\h)+.18}) {$\lab U$};
 \foreach \bit [count=\j] in \m{
  \ifnum\bit=1\def\shadecolor{figBlueText}\def\fillcolor{figBlueTint}\def\symb{P}\else
  \def\shadecolor{figGreenText}\def\fillcolor{figGreenTint}\def\symb{F}\fi
  \ifnum\j=2\let\fillcolor\shadecolor\def\shadecolor{white}\fi
  \path[fill=\fillcolor] ({.85+.98*\j},{.16-.49*\off}) rectangle ({1.79+.98*\j},{.20-.49*(\off+\h)});
  \node[text=\shadecolor,font=\sffamily\footnotesize\bfseries] at ({1.32+.98*\j},{.18-.49*(\off+.5*\h)}) {\symb};
 }}
\draw[ink,line width=.85pt] (2.82,.215)--(3.74,.215);
\draw[muted!35] (9.34,.72)--(9.34,-3.22);
\node[anchor=west] at (9.93,.54) {\paneltitle{Node 2}};
\draw[muted!35] (10.05,.18)--(14.44,.18);
\node[anchor=west,text=figBlueText,font=\sffamily\small\bfseries] at (9.93,-.27) {Pauli sites};
\node[anchor=west,text=figBlueText,font=\small] at (9.93,-.94) {$2U+4U=6U$};
\node[anchor=west,text=figGreenText,font=\sffamily\small\bfseries] at (9.93,-1.95) {Face sites};
\node[anchor=west,text=figGreenText,font=\small] at (9.93,-2.62) {$2U+2U+4U=8U$};
\end{tikzpicture}
\figtext{\label{fig:nodes}Each row is a register drawn to scale. It visits three Pauli nodes (P) and four face nodes (F).
Every column has the same totals as the highlighted column.}
\end{diagram}

\begin{proposition}[Balanced interpolation]\label{prop:balanced}
Let $N=14U$ with $U\ge1$ integral. For any $w$ outside a finite
set of qubit rays there is a vector polynomial $W$ with $W(0)=w^{\otimes N}$
and $\deg W\le N/2+115$. Near each $j\in\{1,\ldots,7\}$, $W$ is a sum of
at most $24^5$ analytically weighted products of five qubit powers.
At $j$ each product has $6U$ Pauli sites and $8U$ face sites.
\end{proposition}

The factor $12/24$ halves the degree up to the displayed additive term. Orders $0$ through $U+16$ at each of the seven
nodes give $7(U+17)$ coefficients, enough to recover $W(0)$.
Appendix~\ref{sec:trace} gives the construction. Evaluating at $N+1$
ordinary inputs and interpolating in the input covers the exceptional rays.

\subsection{Recovering derivatives by Boolean interpolation}\label{sec:mask}
In a single product of Proposition~\ref{prop:balanced}, write site $i$
as $v_i+\Delta_i(t)$ in a local coordinate with $\Delta_i(0)=0$.
The node value $v_i$ is cheap. The displacements are expensive if we
enumerate the subsets on which they occur. Instead we will evaluate
products in which some displacements have been switched off, and
reuse each resulting list for every Taylor order.

Consider three sites and two bits $y_1,y_2$. Multiply the three
displacements by $1-y_1$, $1-y_2$ and $1-y_1-y_2$, respectively.
At $y=00$ the product is unchanged. Each of the other three masks
fixes two sites at their node values.
\begin{center}
\small
\renewcommand{\arraystretch}{1.17}
\begin{tabular}{@{}c ccc l@{}}
\toprule
Mask & Site 1 & Site 2 & Site 3 & Sites held at their node value\\ \midrule
$00$&$1$&$1$&$1$&None, the desired coefficient\\
$10$&$\mathbf0$&$1$&$\mathbf0$&1 and 3\\
$01$&$1$&$\mathbf0$&$\mathbf0$&2 and 3\\
$11$&$\mathbf0$&$\mathbf0$&$-1$&1 and 2\\
\bottomrule
\end{tabular}
\end{center}

Let $f(y)$ be the first Taylor coefficient of the modified product.
It is affine in $y$, since at most one displacement can occur. Hence
\[
 \underbrace{f(0,0)}_{\text{all sites moving}}
 =\underbrace{f(1,0)}_{\text{site 2 moves}}
 +\underbrace{f(0,1)}_{\text{site 1 moves}}
 -\underbrace{f(1,1)}_{\text{site 3 reversed}} .
\]
The minus sign compensates for the reversed displacement of site three.
The same formula recovers the constant term. The example explains both
the use of affine multipliers and the benefit of sharing masks across orders.

To recover higher orders, use $m$ bits and choose affine multipliers $s_i(y)$ satisfying $s_i(0)=1$.
At order $j$ at most $j$ displacements occur, so each coefficient
has degree at most $j$ as a polynomial in the bits after using
$y_i^2=y_i$. A monomial of degree $h$ averages to
$\binom{w}{h}/\binom mh$ over masks of weight $w$. The layer mean
is therefore a polynomial of degree at most $j$ in $w$.
If $m-a\ge U+16$, its values on layers $a,\ldots,m$ determine its
value at zero for every required order. Appendix~\ref{sec:recovery} derives the weights.
Taking $m$ just above $U$ limits the number of masks. The small excess
lets us discard the sparsest layers, where very few sites would be fixed.

To estimate the cost of a mask $y$, write $f_P(y),f_F(y)$ for the numbers of fixed Pauli and face sites.
All remaining sites with the same register and multiplier still form
a power of one spinor. The power has a
common list with polynomial coefficients. Substituting the moving spinor
into those polynomials gives all Taylor orders on that one list. The normalized cost
of a mask at trial rate $b$ is therefore bounded, up to a constant, by
\[
 \frac{2^{p_F f_F(y)}2^{b(N-f_P(y)-f_F(y))}}{2^{bN}}
   =2^{-b f_P(y)-(b-p_F)f_F(y)} .
\]
Summing over the required masks gives the quantity from
\eqref{eq:cost} before the interpolation overhead,
\begin{equation}\label{eq:Z}
 Z_b=\sum_{|y|\ge a}2^{-b f_P(y)-(b-p_F)f_F(y)} .
\end{equation}
We need a distribution of multipliers for which $\E Z_b$ is exponentially small.

\clearpage
\subsection{Mask design by entropy cancellation}\label{sec:entropy}
Take $s_i(y)$ equal to one minus the sum of $k$ selected bits. It fixes
the site precisely when the sum is one. For a mask of marked fraction
$x$, sampling the $k$ slots independently gives hit probability
$A_k(x)=kx(1-x)^{k-1}$. A single bit works well for dense masks.
For sparse masks the best length grows roughly as $1/x$.
\begin{diagram}
\begin{tikzpicture}[x=1cm,y=1cm,
one/.style={figBlue,line width=1pt},three/.style={figGreenLine,line width=1.1pt},
twelve/.style={ink,line width=1pt,dash pattern=on 3.2pt off 1.8pt},
forty/.style={muted,line width=1.2pt,line cap=round,dash pattern=on .2pt off 2.1pt}]
\begin{scope}[x=17.5cm,y=4.22cm]
\foreach \y/\lbl in {0/0,.2/0.2,.4/0.4}{
 \draw[muted!25] (0,\y)--(.5,\y);
 \node[left,text=muted,font=\footnotesize] at (0,\y) {$\lbl$};}
\foreach \x/\lbl in {0/0,.1/0.1,.2/0.2,.3/0.3,.4/0.4,.5/0.5}{
 \draw[muted] (\x,0)--++(0,-.013);
 \node[below,text=muted,font=\footnotesize] at (\x,-.01) {$\lbl$};}
\draw[muted] (0,.52)--(0,0)--(.5,0);
\foreach \k/\style in {1/one,3/three,12/twelve,40/forty}{
 \draw[\style] plot[domain=0:.5,samples=161,variable=\t] (\t,{\k*\t*(1-\t)^(\k-1)});}
\foreach \k/\col in {3/figGreenLine,12/ink,40/muted}{
 \filldraw[fill=\col,draw=white,line width=.5pt] ({1/\k},{(1-1/\k)^(\k-1)}) circle (2.55pt);}
\node[font=\footnotesize,text=ink] at (.25,-.147) {Marked fraction $x$};
\node[rotate=90,text=ink,font=\small] at (-.059,.26) {$A_k(x)$};
\end{scope}
\draw[muted!35] (9.41,-.51)--(9.41,2.20);
\node[font=\sffamily\footnotesize\bfseries,text=ink] at (10.87,2.04) {Length $k$};
\node[font=\sffamily\footnotesize\bfseries,text=ink] at (13.15,2.04) {Peak at $x$};
\foreach \y/\k/\style/\peak in {1.40/1/one/1,.81/3/three/{1/3},.22/12/twelve/{1/12},-.37/40/forty/{1/40}}{
 \draw[\style] (10.03,\y)--(10.91,\y);
 \node[text=ink,font=\small] at (11.46,\y) {$\k$};
 \node[text=ink,font=\small] at (13.15,\y) {$\peak$};}
\end{tikzpicture}
\figtext{\label{fig:hits}Probability that exactly one of $k$ sampled bits is marked.
Dots mark the peaks visible on $[0,1/2]$. Mixing lengths lets one sampling law cover different marked fractions.}
\end{diagram}
The number of masks at density $x$ is at most $\exp(mH(x))$ with
$H(x)=-x\ln x-(1-x)\ln(1-x)$. A bounded set of fixed lengths gives
only $O(x)$ hits per site near zero. The entropy there is larger by
a logarithmic factor. The series for $-\ln x$ suggests a distribution
on the lengths that produces precisely the missing factor,
\[
 \Pr(K=k)=\frac1{k(k-1)}\ (k\ge2),\qquad
 \E A_K(x)=x\sum_{j\ge1}\frac{(1-x)^j}{j}=-x\ln x .
\]
More precisely, writing $c=1-2^{p_F-b}$, a face site with hit
probability $P$ contributes $1-cP$ in expectation. Its log cost is
at most $-cP$. A suitable multiple of the displayed hit rate can
therefore cancel the singular entropy term. Appendix~\ref{sec:density}
uses a shifted, capped law so that the set of multipliers stays finite.

On Pauli sites we pair bits from two groups. At a fixed total density,
an imbalance between groups helps a pair hit exactly once. For instance,
with equal group sizes and independent marks of probabilities $x\pm t$,
the hit probability is $2x(1-x)+2t^2$. The actual, unequal groups use
a shuffle. Lemma~\ref{lem:curve} proves concavity of the log bound in
the difference of the two densities, leaving one scalar estimate.

\subsection{The common list and its specializations}\label{sec:generic-end}
\begin{proof}[Proof of Theorem~\ref{main:q}]
Take $b=0.39$, $m=100000\ell$, $a=\ell$, $U=99998\ell$ and $N=14U$.
The margin $m-a-U=\ell$ covers the extra $16$ orders for $\ell\ge16$.
Appendix~\ref{sec:density}
proves $\E Z_b\le\operatorname{poly}(m)e^{-10^{-9}m}$, using $75$
certified scalar intervals. Each recursive group has width at most
$2N/7$ and the multiplier alphabet is fixed. By Appendix~\ref{sec:recovery}
the normalized cost in \eqref{eq:cost} is at most
\[
 \underbrace{(N+1)}_{\text{input samples}}\,
 \underbrace{7\cdot24^5}_{\text{nodes and branches}}\,
 \underbrace{C_F}_{\text{face list}}\;\E Z_b .
\]
The exponential saving absorbs the prefactor. Lemma~\ref{lem:rec}
gives a strict rate below $b$, including bounded remainders. The
minimum common length is at most the expected length of this list.
\end{proof}
Each list comes with homogeneous coefficient polynomials $P_i$ of
degree $n$ for the power of $u\ket0+v\ket1$. Corollary~\ref{cor:t2}
uses $2^{-n/2}P_i(1,e^{i\pi/4})$ on $s_i$. Extracting coefficients in
$\Psi_n$ gives $\binom nj^{-1/2}[z^j]P_i(1,z)$ on that same $s_i$
for the normalized weight-$j$ Dicke state.
\clearpage
\section{Qutrit magic states via Fourier expansion}\label{sec:carry}
\subsection{The two-copy decomposition}
For qubits, fixing sites reduced the cost of the surviving power.
For qutrits we can reduce the cost by changing only the phase of a
pair. Use signed representatives $\sigma(0)=0$, $\sigma(1)=1$,
$\sigma(2)=-1$ in $\F_3$. In the sum and difference coordinates
$(s,d)=(u+v,u-v)$ the amplitude of a pair satisfies
\[
 T_3(u)T_3(v)=\tfrac13\zeta^{-2\sigma(s)}\omega^{sd^2}.
\]
Indeed $d=0$ gives $u=v=-s$. For $d\ne0$ the labels are distinct,
$\sigma(u)+\sigma(v)=\sigma(s)$ and $d^2=1$.
At fixed $s$ the remaining phase is quadratic in $d$. Enumerating
the three sums gives $\chi_3(T_3^{\otimes2})\le3$. At our target
$x=1.6777$ the normalized cost $3/x^2$ exceeds one.

\subsection{A cheaper resource with the same sum label}\label{sec:para}
Keep $s$ free. Removing the ninth root leaves a cubic phase in the
two variables. We will count two types of unnormalized pairs,
\[
 \underbrace{W_e(s,d)=\zeta^{e\sigma(s)}\omega^{sd^2}}_{\text{active},\ e=\pm1},
 \qquad
 \underbrace{D(s,d)=\omega^{sd^2}}_{\text{neutral}} .
\]
A physical pair gives $W_1$ up to a scalar and a Pauli phase.
If $\chi_3(D^{\otimes j})=O(A^j)$ for some $A<x^2$, each conversion
from active to neutral multiplies the cost in \eqref{eq:cost} by
$r=A/x^2<1$. This suggests expanding the neutral pairs jointly.

\subsection{Three affine lines on the ternary parabola}\label{sec:parabola}
Fourier transformation of $s$ gives
$\sum_s\omega^{s(d^2-a)}=3\ind_{a=d^2}$. The transformed pair is a
uniform sum over the three points $p_i=(i^2,i)$ with $i\in\F_3$.
In two copies there are nine points $(p_i,p_j)$. Change coordinates
from $(a,b)$ to $(t,v)=(a+b,a-b)$ for $a,b\in\F_3^2$.
Swapping $i$ and $j$ fixes $t$ and negates $v$. For $i\ne j$ the
two points thus lie on the same line, with midpoint on the plane $v=0$.
On this plane write $t=(u,z)$. The function $q=u+z^2$ separates the
missing diagonal points from the extra midpoints in Figure~\ref{fig:parabola}.
\begin{diagram}
\begin{tikzpicture}[x=1cm,y=1cm,>=Stealth,
sign/.style={circle,inner sep=0pt,minimum size=13.6pt,font=\small,line width=.55pt},
remove/.style={sign,fill=figGreenTint,draw=figGreenLine,text=figGreenText},
add/.style={sign,fill=figBlueTint,draw=figBlue,text=figBlueText}]
\node at (3.79,.72) {\paneltitle{Three lines through six off-diagonal points}};
\node at (11.64,.72) {\paneltitle{Correction on the plane $v=0$}};
\draw[muted!35] (.05,.33)--(15.17,.33) (7.92,.19)--(7.92,-3.74);
\foreach \xx/\tit in {1.49/{-1},3.18/{0},4.87/{1}}{
 \node[text=muted,font=\footnotesize] at (\xx,-.04) {$c=\tit$};}
\node[text=muted,font=\footnotesize] at (6.55,-.04) {$t=(u,z)$};
\foreach \yy/\i/\j/\u/\z in {-.8/0/1/1/1,-1.84/0/2/1/2,-2.88/1/2/2/0}{
 \node[text=ink,font=\small] at (.42,\yy) {$\ell_{\i\j}$};
 \draw[muted!80,line width=.75pt] (1.49,\yy)--(4.87,\yy);
 \foreach \xx in {1.49,4.87}{\fill[figBlue] (\xx,\yy) circle (3.55pt);}
 \node[remove] at (3.18,\yy) {$-$};
 \node[text=figGreenText,font=\small] at (6.55,\yy) {$(\u,\z)$};}
\foreach \i in {0,1,2}{
 \draw[muted!35] ({10.62+1.28*\i},-.80)--({10.62+1.28*\i},-2.88);
 \draw[muted!35] (10.62,{-.8-1.04*\i})--(13.18,{-.8-1.04*\i});
 \node[font=\footnotesize,text=muted] at ({10.62+1.28*\i},-.04) {$\i$};
 \node[font=\footnotesize,text=muted] at (9.8,{-.8-1.04*\i}) {$\i$};}
\node[text=ink,font=\small] at (14.14,-.04) {$u$};
\draw[->,muted] (13.49,-.04)--(13.89,-.04);
\node[text=ink,font=\small] at (9.05,-1.53) {$z$};
\draw[->,muted] (9.05,-1.82)--(9.05,-2.32);
\foreach \xx/\yy in {0/0,2/1,2/2}{\node[add] at ({10.62+1.28*\xx},{-.8-1.04*\yy}) {$+$};}
\foreach \xx/\yy in {2/0,1/1,1/2}{\node[remove] at ({10.62+1.28*\xx},{-.8-1.04*\yy}) {$-$};}
\node[font=\footnotesize,text=figBlueText] at (3.23,-3.68) {Off-diagonal points at $c=\pm1$};
\node[font=\footnotesize,text=figBlueText] at (10.27,-3.68) {Add at $q=0$};
\node[font=\footnotesize,text=figGreenText] at (13.48,-3.68) {Remove at $q=2$};
\end{tikzpicture}
\figtext{\label{fig:parabola}Each line contributes an unwanted midpoint at $c=0$.
Its coordinate $t$ locates the corresponding minus sign in the grid. A plus restores
a missing diagonal point. Blank sites need no correction.}
\end{diagram}

\clearpage
The three lines, each a stabilizer, supply all six off-diagonal
points. Denote their summed indicator by $L$ and the transformed
$D^{\otimes2}$, scaled to an indicator, by $X$. For example,
$\ell_{01}$ has $t=(1,1)$ and $v=c(1,1)$ with $c\in\F_3$.
Its midpoint accounts for the minus sign at the center of the grid.
More generally $\ell_{ij}$ consists of the three points
$(p_i+p_j,c(p_i-p_j))$ as $c$ ranges over $\F_3$.

It remains to correct the plane $v=0$. The target points on this plane have $t=-p_i$. The unwanted midpoints
have $t=(2,0)-p_i$ since $\sum_i p_i=(2,0)$. With $t=(u,z)$, these
are the levels $q=0$ and $q=2$ of $q=u+z^2$, respectively.
The correction $\ind_{q=0}-\ind_{q=2}$ has zero mean, so its
Fourier expansion needs only two characters. Writing
$Q_h=\ind_{v=0}\omega^{hq}$ gives
\begin{equation}\label{eq:square}
 X=L+\tfrac13\sum_{h=1,2}(1-\omega^{-2h})Q_h .
\end{equation}
Both $Q_h$ are quadratic phases on a subspace. Thus
$\chi_3(D^{\otimes2})\le5$ and $A=\sqrt5$ is admissible. Sharing the
correction across squares reduces the four-copy count from $25$ to
$24$ and gives $A=2.184$ in long powers (Appendix~\ref{sec:transfer}).

\subsection{Converting pairs by Fourier expansion of carries}\label{sec:onecheck}
We now have a useful price for $D$. To convert active pairs to $D$,
we need a phase that cancels their ninth roots. Start with two pairs
of sign $+1$ and form the ordinary integer difference
$t=\sigma(s_1)-\sigma(s_2)$. Write $L_0=t\bmod3$ and
$K=(t-\sigma(L_0))/3\bmod3$. For instance, $t=2$ has signed residue
$-1$ and carry $1$. Character orthogonality gives
\[
 1=3\ind_{K=0}-\omega^K-\omega^{-K}.
\]
Multiplying by the first character has exactly the desired effect on
the second pair,
\[
 \zeta^{\sigma(s_1)+\sigma(s_2)}\omega^K
 =\zeta^{2\sigma(s_1)}\zeta^{-\sigma(L_0)} .
\]
Only the first label retains its original type of phase. The extra
factor costs one $T_3$ evaluated at the affine label $-L_0$ by
postselection. The other character exchanges the two roles.

A single carry can cancel several phases at once. Form $K$ from a signed sum of many labels. With input signs all positive, a coefficient $-1$ cancels
the corresponding ninth root in the $\omega^K$ term. Figure~\ref{fig:digit}
shows the effect of a check on four inputs.
\begin{diagram}
\begin{tikzpicture}[x=1cm,y=1cm,>=Stealth]
\node[anchor=east] at (2.56,.63) {\paneltitle{Pair}};
\foreach \i in {1,2,3,4}{\node[text=ink,font=\small] at ({1.94+2.04*\i},.63) {$\i$};}
\node at (13.63,.63) {\paneltitle{Residue phase}};
\draw[muted!35] (.11,.26)--(15.24,.26) (11.70,.07)--(11.70,-2.96);
\node[anchor=east,text=ink,font=\small] at (2.56,-.18) {Input};
\node[anchor=east,text=ink,font=\small] at (2.56,-1.08) {Check sign};
\node[anchor=east,text=ink,font=\small] at (2.56,-1.99) {Output};
\foreach \i/\sg/\labelout/\clr in {1/+1/{W_{-1}}/figBlueText,2/+1/{W_{-1}}/figBlueText,3/-1/D/figGreenText,4/-1/D/figGreenText}{
 \node[text=ink,font=\small] at ({1.94+2.04*\i},-.18) {$W_1$};
 \draw[->,line width=.7pt,\clr] ({1.94+2.04*\i},-.49)--({1.94+2.04*\i},-1.65);
 \node[fill=white,text=\clr,font=\small,inner sep=1.5pt] at ({1.94+2.04*\i},-1.05) {$\sg$};
 \node[text=\clr,font=\small] at ({1.94+2.04*\i},-1.99) {$\labelout$};}
\draw[figBlue!60] (3.18,-2.34)--(6.82,-2.34);
\draw[figGreen!60] (7.26,-2.34)--(10.90,-2.34);
\node[text=figBlueText,font=\footnotesize] at (5,-2.78) {Active \quad $1+1\equiv-1$};
\node[text=figGreenText,font=\footnotesize] at (9.08,-2.78) {Neutral \quad $1-1=0$};
\node[text=ink,font=\small] at (13.63,-.18) {$\zeta^{-\sigma(L_0)}$};
\draw[->,muted,line width=.7pt] (13.63,-.54)--(13.63,-1.65);
\node[text=ink,font=\small] at (13.63,-1.99) {$T_3$ at $-L_0$};
\node[text=muted,font=\footnotesize] at (13.63,-2.78) {One extra copy};
\end{tikzpicture}
\figtext{\label{fig:digit}The character $\omega^K$ changes the four phase coefficients to
$(2,2,0,0)$. Reducing modulo three leaves two active pairs and two neutral pairs.
One extra copy of $T_3$ supplies the residue phase. We omit Pauli phases and postselection.}
\end{diagram}
At $A=2.184$, the relative cost $xr^j$ for $j$ conversions is
$1.0101$ for $j=2$ and $0.7838$ for $j=3$, to four decimal places.
These are costs of individual terms. The full sum over characters
must still leave room for the residual term.

\clearpage
\subsection{Balancing the residual and character costs}\label{sec:balance}
Apply $k$ checks to $b$ active pairs. Each check takes a signed sum
of the labels and subtracts an independent uniform offset modulo nine.
Write $K$ for the vector of carries and $P$ for the product amplitude.
The single-check identity becomes
\begin{equation}\label{eq:carry}
 P=3^k\ind_{K=0}P-\sum_{h\in\F_3^k\setminus\{0\}}\omega^{h\cdot K}P .
\end{equation}
Adding a check makes it harder for an assignment to survive in the
first term, but triples the number of characters including zero.
The two terms in \eqref{eq:carry} therefore give competing contributions
to the normalized cost \eqref{eq:cost}.

For the residual term, a given assignment of all $b$ sum labels passes one check with
probability $1/3$. The expected number of surviving assignments
is $3^{b-k}$. Each costs one stabilizer. When three differ only in
one coordinate we can retain the free pair at cost $x^2<3$.
Write $J\le1$ for the resulting average cost factor per check.

To bound the character terms, use four dedicated columns per check,
two of each sign, and $p'$
pairs of opposite random columns, with $b=4k+2p'$. Each nonzero
digit of $h$ converts two dedicated pairs and returns a single at
relative cost $xr^2$. The partial cancellation in Figure~\ref{fig:digit}
now occurs once per nonzero digit. A column $v$ converts its pair when
$h\cdot v=-1$. Thus $v,-v$ together yield one neutral pair whenever
$h\cdot v\ne0$, with probability $2/3$ for fixed $h\ne0$. Each
random column pair thus contributes an average factor $(1+2r)/3$.
Summing the dedicated factors over the three choices of a digit
gives $1+2xr^2$. Appendix~\ref{sec:checks} proves independence and
bounds \eqref{eq:cost} by $R+C$, where
\begin{equation}\label{eq:means}
 R=(3/x^2)^b(J/3)^k,\qquad C=((1+2r)/3)^{p'}(1+2xr^2)^k .
\end{equation}
With $b$ fixed, increasing $k$ by one reduces $p'$ by two.
Hence $R$ decreases and $C$ increases, as in Figure~\ref{fig:costs}.
\begin{diagram}
\begin{tikzpicture}[x=1cm,y=1cm]
\node at (.63,.64) {\paneltitle{Checks}};
\fill[figBlue] (2.20,.53) rectangle (2.47,.76);
\node[font=\small,anchor=west,text=ink] at (2.55,.64) {Residual $R$};
\fill[figGreen] (6.68,.53) rectangle (6.95,.76);
\node[font=\small,anchor=west,text=ink] at (7.03,.64) {Characters $C$};
\node[font=\small,text=figBlueText] at (10.98,.64) {$R$};
\node[font=\small,text=figGreenText] at (12.66,.64) {$C$};
\node[font=\small,text=ink] at (14.50,.64) {$R+C$};
\draw[muted!35] (-.16,.24)--(15.34,.24);
\fill[figHighlight] (-.16,-1.78) rectangle (15.34,-.97);
\foreach \x in {0,0.5,1,1.5,2}{
 \draw[muted!25] ({1.58+3.62*\x},.05)--({1.58+3.62*\x},-2.92);
 \node[text=muted,font=\footnotesize] at ({1.58+3.62*\x},-3.23) {$\x$};}
\foreach \k/\y/\a/\b/\rval/\cval/\sumval in {
549/-.39/1.394843/1.511527/1.395/0.117/1.512,
550/-1.375/.451119/.938168/0.451/0.487/0.938,
551/-2.36/.145900/2.178886/0.146/2.033/2.179}{
 \ifnum\k=550\def\emp{\boldmath}\def\col{figBlueText}\else\def\emp{}\def\col{ink}\fi
 \node[font=\small\emp,text=\col] at (.63,\y) {$\k$};
 \fill[figBlue] (1.58,{\y-.235}) rectangle ({1.58+3.62*\a},{\y+.235});
 \fill[figGreen] ({1.58+3.62*\a},{\y-.235}) rectangle ({1.58+3.62*\b},{\y+.235});
 \node[font=\small,text=ink] at (10.98,\y) {$\rval$};
 \node[font=\small,text=ink] at (12.66,\y) {$\cval$};
 \node[font=\small\emp,text=\col] at (14.50,\y) {$\sumval$};}
\draw[muted!50] (1.58,-2.91)--(9.68,-2.91);
\draw[white,line width=1.65pt] (5.2,.08)--(5.2,-2.91);
\draw[ink,densely dashed,line width=.75pt] (5.2,.08)--(5.2,-2.91);
\node[font=\footnotesize,text=ink] at (12.73,-3.23) {Required \quad $R+C<1$};
\end{tikzpicture}
\figtext{\label{fig:costs}Relative costs for $b=9724$, $A=2.184$, $x=1.6777$ and $J=1-(3-x^2)39/243$.
Only $k=550$ brings the sum below the dashed line at one. With one fewer check, $R$ alone exceeds one.
With one more, $C$ does. Appendix~\ref{sec:parameter} verifies the bound before rounding.}
\end{diagram}

\begin{proof}[Proof of Theorem~\ref{main:t}]
For $x=1.6777$ and $A=2.184$, take $(b,k)=(9724,550)$ and
$J=1-(3-x^2)39/243$. Appendix~\ref{sec:parameter} proves $R+C<1$.
Every branch strictly decreases twice the number of active pairs plus
the number of singles. The bounded active remainder and one joint
neutral list satisfy the leaf bound in Lemma~\ref{lem:finite}.
It follows that $\E D_n=O(x^n)$. Finally $x^{1000}<3^{471}$.
\end{proof}
The simpler rule using only \eqref{eq:square} gives exponent below
$0.474$ on blocks of $9728$ physical sites (Appendix~\ref{sec:parameter}).

\clearpage
\subsection{Further applications to parity-even qutrits}\label{sec:apps}
The distinction between a single input and a common list also arises
within the qutrit subspace $V_+=\{(a,b,b):a,b\in\C\}$. It contains
the Norrell state $N=(0,1,1)$ and the Hadamard eigenstate
$H_3=(1+\sqrt3,1,1)$, up to normalization. The two arguments below
exploit different features of this subspace.

For the Norrell state, $N^{\otimes2}$ is the indicator of $s^2+t^2=2$ over
$\F_3$. Moving the right-hand side to $0$ leaves a single point,
while moving it to $1$ returns a Clifford image of the same pair.
A Fourier expansion can therefore return shorter powers of $N$.
This gives the following improvement on the rate obtained by repeating
the five-copy, ten-term certificate~\cite{board}. The recursion and
the choice of code at each width are given in Appendix~\ref{app:norrell}.

\begin{proposition}[Norrell powers]\label{prop:norrell}
Let $y$ be the positive real root of $y^3=3y+6$.
For every integer $n\ge1$,
\[
 \chi_3(N^{\otimes n})\le8y^{n/2}.
\]
In particular $\gamma_3(N)\le\tfrac12\log_3 y<0.389886729$.
\end{proposition}

For a common list on $V_+$ we use four stabilizer cubes that form a basis of
$\Sym^3(V_+)$. In a product of $24$ such cubics, many basis words
have the same coefficient because they have identical counts
of the four letters. Matching that coefficient once can remove
the whole class of words. Appendix~\ref{app:even} gives the resulting
finite linear system and verifies its nonsingularity.

\begin{proposition}[Parity-even subspace]\label{prop:even}
Let $\kappa_n^+$ be the least cardinality of a set $S\subseteq\Stab_3(n)$
such that $\Sym^n(V_+)\subseteq\Span S$. Then, for $K=245595459744100$,
\[
 \kappa_{72}^+\le K,\qquad
 \lim_{n\to\infty}\frac{\log_3\kappa_n^+}{n}
 \le\frac{\log_3 K}{72}<0.418895972 .
\]
\end{proposition}

\section{From stabilizer rank to exact circuit amplitudes}\label{sec:algorithm}
Theorems~\ref{main:q} and~\ref{main:t} bound the expected lengths of
exact decompositions. A time bound must also account for finding the
terms, computing their coefficients and adding their contributions.
We can do all three deterministically. The key is to find a shortest
list on a small block and reuse it throughout the circuit. As the
block grows, the logarithm of the list length per gate approaches
the rank exponent.

Write $D_2(z)=\operatorname{diag}(1,z)$ and
$D_3=\operatorname{diag}(1,\zeta,\zeta^{-1})$, so that $D_2(e^{i\pi/4})$
and $D_3$ prepare $T_2$ and $T_3$ from the respective uniform states.
We use standard Clifford generators with fixed phases. Let $L$ be
the bit length of the circuit description and two basis strings $x,y$.

\begin{corollary}[Exact circuit amplitudes]\label{cor:amplitude}
Let $C$ be a Clifford circuit augmented by $t$ uses of the same
gate, $D_2(z)$ for qubits or $D_3$ for qutrits. The following bounds
hold for uniform deterministic algorithms using polynomial space.
\begin{itemize}
\setlength{\itemsep}{1pt}\setlength{\parskip}{0pt}
\item For $D_2(z)$, all coefficients of $\langle y|C(z)|x\rangle$
can be computed in $2^{\Gamma_2 t+o(t)}\operatorname{poly}(L)$ bit operations.
\item For $D_3$, the exact value of $\langle y|C|x\rangle$
can be computed in $3^{\gamma_3(T_3)t+o(t)}\operatorname{poly}(L)$ bit operations.
\end{itemize}
\end{corollary}
In particular the respective time bounds are $O(2^{b_2t})$ and
$O(3^{b_3t})$ up to polynomial factors, for some $b_2<0.39$ and
$b_3<0.471$. The qubit output is a polynomial of degree at most $t$.
Specializing it at $z=e^{i\pi/4}$ gives the Clifford+$T$ amplitude.

\clearpage
\subsection{A uniform algorithm using small blocks}\label{sec:blocks}
\begin{proof}[Proof of Corollary~\ref{cor:amplitude}]
For a gate in dimension $p$ with diagonal entries
$d_0,\ldots,d_{p-1}$, supply the unnormalized ancilla
$v=\sum_j d_j\ket j$. Subtract the data register from the ancilla
modulo $p$ and postselect the ancilla on zero. On basis states this reads
\[
 \ket a\otimes v\ \longmapsto\
 \sum_j d_j\ket a\ket{j-a}\ \longmapsto\ d_a\ket a .
\]
The subtraction is Clifford. Replacing all $t$ gates in this way
expresses the desired amplitude as a single linear functional of
$v^{\otimes t}$, implemented by a Clifford circuit with fixed input
and output conditions~\cite{qpg}. All dependence on $z$ in the
qubit case is now in the ancillas.

First fix a block width $m$ and write $t=qm+s$ with $0\le s<m$.
For qubits choose a shortest list spanning the $m+1$ weight indicators
$D_{m,j}$ of Section~\ref{sec:geometry}. For qutrits choose a shortest
list spanning $v^{\otimes m}=3^{m/2}T_3^{\otimes m}$. Denote their
respective lengths by $r_2(m)=\kappa_m$ and
$r_3(m)=\chi_3(T_3^{\otimes m})$. Solving for the weight indicators
on the same list gives
\[
 v^{\otimes m}=\sum_{j=0}^{m}z^j D_{m,j}
 =\sum_{\ell=1}^{r_2(m)} P_\ell(z)s_\ell .
\]
The qutrit coefficients are scalars. Use this block expansion $q$
times and the computational basis on the last $s$ sites. This gives
at most $r_p(m)^q p^s$ products. For each product evaluate one
Clifford amplitude, multiply by the product of the coefficients,
and add to the running sum. Only one product and the accumulated
answer need to be stored alongside the block list.

It remains to find the list. We let the block grow slowly enough
that we can afford to test every candidate up to the optimal length. Take
\[
 m=\max\{1,\lfloor\tfrac12\log_p\log_2(t+4)\rfloor\}.
\]
Enumerate the $p^{O(m^2)}$ stabilizer rays via their affine supports
and quadratic phases~\cite{hdm}. Choose representatives whose nonzero
entries are fourth roots of unity for qubits and cube roots for qutrits.
Test tuples in increasing size up to $p^m$, comparing their ranks
before and after adjoining the target columns. The first successful
tuple is independent, so a nonsingular row minor gives all coefficients.
Since $p^m=O(\sqrt{\log t})$, the search costs
$p^{O(m^2p^m)}=t^{o(1)}$ bit operations.

Each representative on a $d$-dimensional affine support is $p^{d/2}$
times a Clifford preparation with known phase. Prepare $d$ uniform
digits, apply the quadratic phase and embed the digits by an affine
map~\cite{hdm}. Each resulting circuit amplitude, including its phase,
is computable in polynomial time by quadratic Gauss sums~\cite{bk}.

Work in a fixed basis of a number field containing all gate constants.
Block minors have order at most $p^m$ and entries in a fixed finite set.
By Cramer's rule the block coefficients have a common integer denominator
$B$ and numerators of bit length polynomial in $p^m$, using the field
norm to clear the determinant. All entries of the unnormalized representatives are algebraic integers.
Expanding the Clifford gates in the computational basis
therefore gives a common denominator $B^q D^{O(L+t)}$ for a fixed
integer $D$. Each coefficient sums at most exponentially many
products of polynomial bit length, so its bit length stays polynomial.

Finally, $m\to\infty$ and $s=o(t)$. Thus
\[
 \frac1t\log_p\!\bigl(r_p(m)^q p^s\bigr)
 =\frac{qm}{t}\,\frac{\log_p r_p(m)}{m}+\frac{s}{t}
 \ \longrightarrow\
 \begin{cases}\Gamma_2 & (p=2),\\ \gamma_3(T_3)&(p=3).\end{cases}
\]
No precomputed lists are needed.
\end{proof}

\clearpage
\noindent
The search proves an asymptotic bound and can be impractical.
For a concrete qubit algorithm, apply the five-copy rule of
Proposition~\ref{prop:five} directly to the ancillas. Each step
absorbs four sites into three branches. For $t\ge1$, taking
$d=\lfloor(t-1)/4\rfloor$ steps and expanding the remaining sites
in the computational basis gives at most $3^d2^{t-4d}$ Clifford
amplitudes, with no search. This recovers the exponent $(\log_2 3)/4$.

\subsection{Weight enumeration with quadratic phases}\label{sec:enumerator}
The qubit output has a direct counting interpretation. Let
$G\in\F_2^{t\times k}$ have full column rank, let $a\in\F_2^t$,
and let $P$ be a quadratic polynomial modulo four in $k$ bits
with even coefficients on mixed terms. Consider
\[
 F(z)=\sum_{u\in\F_2^k} i^{P(u)} z^{|a+Gu|}.
\]
With $P=0$ the coefficient of $z^j$ counts words of weight $j$ in
the affine space $a+\operatorname{im}G$. A phase can make words
of the same weight cancel. For instance, $Gu=(u_1,u_2,u_1+u_2)$
and $a=0$ give $1+3z^2$ for $P=0$ and $1+z^2$ for $P=2u_1u_2$.

The row vector $\sum_u i^{P(u)}\langle a+Gu|$ is an unnormalized
stabilizer bra~\cite{hdm}. To prepare its normalized adjoint, start
with $k$ uniform bits and $t-k$ zeros. Apply $i^{-P(u)}$ using phase
and controlled-$Z$ gates, keeping any constant phase as a scalar.
Complete the columns of $G$ to a binary basis, apply that invertible
linear map, and translate by $a$. Denote the resulting Clifford
preparation by $V$. With $H$ the Hadamard gate, we have
\[
 F(z)=2^{(t+k)/2}\langle 0^t| V^\dagger D_2(z)^{\otimes t}
 H^{\otimes t}\ket{0^t}.
\]
Corollary~\ref{cor:amplitude} therefore gives all $t+1$ Gaussian
integer coefficients in $2^{\Gamma_2 t+o(t)}$ bit operations and
polynomial space, uniformly in $k$ and $P$.

\section{Discussion and open problems}\label{sec:discussion}
The same cost test has led to two distinct ways to improve a rate.
The qubit construction uses a polynomial identity to fix many sites
without listing all derivative supports. In the qutrit construction
the number of character terms grows, but each term can convert many
pairs at once. These mechanisms suggest three open problems.

Theorem~\ref{main:q} supplies a common list at each width.
It leaves open whether $\gamma_2(T_2)=\Gamma_2$.
A candidate improvement for the equatorial state could exploit
dependencies that arise only after the coefficients are evaluated
at $e^{i\pi/4}$. A separation would also require a lower bound for
the common length. A second problem is to optimize the auxiliary states jointly.
Our constructions bound the costs of the face state and the neutral pair separately.
In a larger family, an identity for one auxiliary state could return
copies of another. Simultaneous inequalities of the form
\eqref{eq:cost}, together with a common termination argument, may
allow lower prices than treating each auxiliary state on its own.

Finally, an analytic estimate for the mask sum would simplify the
qubit proof. The series in Section~\ref{sec:entropy} explains the sparse end of the
density range. A direct inequality controlling the intermediate densities
would remove the interval check in Appendix~\ref{sec:scalar}.
Finding short lists at moderate widths remains a separate problem.
The qubit layout grows with the input and the sharper qutrit rule
operates on $19448$ physical sites.

\section*{Acknowledgments}
This work was supported by the National Natural Science Foundation of China (Grant. No.~92576114, 12447107), the Guangdong Provincial Quantum Science Strategic Initiative (Grant No.~GDZX2403008, GDZX2503001), and the Guangdong Provincial Key Lab of Integrated Communication, Sensing and Computation for Ubiquitous Internet of Things (Grant No.~2023B1212010007), and by the Guangdong Basic and Applied Basic Research Foundation (Grant Nos.~2026A1515030035 and 2025A1515110223).

\phantomsection

\clearpage
\appendix
\section{Two criteria for recursive expansions}\label{app:principle}
The criteria below both apply to exact linear identities. A child
list contributes one stabilizer per term after a stabilizer-preserving
map, even if a scalar is zero. A tensor product of several lists
contributes the product of their lengths. The two cases differ in
how the recursion terminates and where auxiliary costs are paid.

\subsection{A decreasing integer and a terminal expansion}
The qutrit rule keeps all neutral pairs until a leaf. Their number
can grow along a path. Only the number of active sites has to decrease.

\begin{lemma}[Expected cost of a terminating rule]\label{lem:finite}
Consider a random finitely branching expansion tree. Suppose that
each vertex $v$ carries a positive weight $W_v$ and a nonnegative
integer $h_v$ that strictly decreases along every edge. At each
internal vertex, conditionally on its history $\mathcal H_v$ before
the next draw, suppose
\[
 \E\left[\sum_{u\text{ child of }v}W_u\,\middle|\,\mathcal H_v\right]
 \le W_v .
\]
If every leaf $v$ admits a list of length at most $C_0 W_v$ for one
constant $C_0$, then every realization terminates and the expected
list length at the root is at most $C_0 W_{\rm root}$.
\end{lemma}
\begin{proof}
All paths have length at most the initial height. Induct on $h_v$.
At a leaf the claim holds by hypothesis. Conditional on the first
expansion at $v$, successive applications of the induction hypothesis
bound the expected sum of the lengths by $C_0\sum_u W_u$.
Taking the conditional expectation over the expansion proves the claim.
\end{proof}

\subsection{An exponential saving for a common list}
For the qubit construction, derivatives of several shorter powers
are needed at each step. The next lemma accommodates a bounded
number of recursive lists in each term, as well as the nonrecursive
cost $a_\alpha$ of the fixed sites. A polynomial factor in the
normalized sum can be absorbed by reducing $\epsilon$.
\begin{lemma}[Rate of a recursion with shorter powers]\label{lem:rec}
Let $(L_n)_{n\ge0}$ be a real sequence with $L_0=1$ and $L_n\ge1$. Fix integers $d,K_0\ge1$ and
constants $0<\theta<1$, $b,\epsilon>0$.
Suppose $L_{N+r}\le2^r L_N$ for multiples $N$ of $d$ and $0\le r<d$.
For all sufficiently large such $N$, suppose there is a random
finite family of terms $\alpha$ with nonnegative costs $a_\alpha$
and at most $K_0$ positive integer widths $n_{\alpha i}\le\theta N$,
where $\sum_i n_{\alpha i}\le N$, satisfying
\[
 L_N\le\E\sum_\alpha a_\alpha\prod_i L_{n_{\alpha i}},
 \qquad
 \E\sum_\alpha a_\alpha 2^{-b(N-\sum_i n_{\alpha i})}\le2^{-\epsilon N}.
\]
Then $\limsup_{n\to\infty}n^{-1}\log_2 L_n<b$.
\end{lemma}
\begin{proof}
For $t\ge\max(1,b)$ large enough to bound the finitely many initial
widths, induction gives $L_n\le2^{tn}$. Indeed the normalized sum
only decreases when $b$ is replaced by $t$, and the remainder costs
at most $2^r$. Thus $g=\limsup_n n^{-1}\log_2 L_n$ is finite.
The same upper limit holds on multiples of $d$ by the remainder bound.

If $g\ge b$, take any $t>g$. Some $C_t\ge1$ satisfies
$L_j\le C_t2^{tj}$ for every $j$. Substitution gives
$L_N\le C_t^{K_0}2^{(t-\epsilon)N}$. Hence $g\le t-\epsilon$.
Letting $t$ decrease to $g$ gives a contradiction.
\end{proof}

\clearpage
\section{Constructing the interpolation polynomial}\label{sec:trace}

To prove Proposition~\ref{prop:balanced} we need a polynomial with
two properties. At zero it gives a chosen power. At each of seven
other nodes its local expansion uses the special qubits in
Figure~\ref{fig:nodes}. We first construct it for one input ray
outside a finite exceptional set. Interpolation in the input itself
will then recover a common list for all rays.

\subsection{Trading degree for inverse images}
In homogeneous coordinates $(D,E)$ on the qubit line set
\[
 P=DE(D^4-E^4),\quad Q=D^8+14D^4E^4+E^8,\qquad
 A=P^4,\quad B=Q^3,\quad J=[A:B].
\]
The zero fibre consists of the six Pauli rays with multiplicity
four. The pole fibre consists of the eight face rays with multiplicity
three, as the fourth powers of their slopes are $-7\pm4\sqrt3$.
There are no common zeros, so $J$ has degree $24$.

A regular fibre contains $24$ points. Summing a function over these
points makes it a function of the base coordinate. To recover just
one summand, we multiply by a form vanishing at the other $23$ points.
Use the affine chart $r(x)=(1-2x,x)$, and write $A(x)$ for
$A(r(x))$, with the same convention for other forms.

\begin{lemma}[Trace and selection]\label{lem:trace}
Let $k\ge0$ be an integer and let $G$ be a homogeneous polynomial of
degree $24k$ on $\C^2$ with values in a finite-dimensional complex
vector space. On regular fibres with $V\ne0$, put
\[
 \mathcal T_G(U,V)=V^k\sum_{[D:E]\in J^{-1}([U:V])}
                         \frac{G(D,E)}{B(D,E)^k}.
\]
Then $\mathcal T_G$ extends to a homogeneous polynomial of degree $k$.
For each integer $m\ge1$, take $k=\lceil(m+23)/24\rceil$.
If $x_*\in\C$ and $J(r(x_*))$ is a regular value distinct from zero
and infinity, there exists a scalar form $S$ of degree $24k-m$ such that
\[
 \mathcal T_G(A(x_*),B(x_*))=r(x_*)^{\otimes m},
 \qquad G(D,E)=S(D,E)(D,E)^{\otimes m}.
\]
\end{lemma}
\begin{proof}
The summands are independent of the choice of homogeneous representatives.
At $V=1$ the trace is rational by symmetry in the inverse images.
It stays bounded at every finite value, even at a collision of roots,
since $B$ is a unit in local coordinates over a finite value. Dividing
by $U^k$ at infinity gives the bounded trace of $G/A^k$. Hence the
trace at $V=1$ is polynomial of degree at most $k$. Homogenizing
gives the assertion for general $V$.

Divide $A(D,E)B(x_*)-B(D,E)A(x_*)$ by the linear factor vanishing
at $r(x_*)$. Regularity makes the resulting form nonzero at $r(x_*)$
and zero at the other $23$ points. Multiply by $(D+2E)^{24k-m-23}$
and normalize its value at $r(x_*)$ to one. This gives $S$ and
leaves exactly the desired summand.
\end{proof}

\clearpage
\subsection{Seven evaluations with multiplicity}
For a nonexceptional ray write $w=c\,r(x_*)$.
We work with $r(x_*)$ and multiply the result by $c^N$ at the end.
Use register widths $(m_1,\ldots,m_5)=2U(1,1,1,2,2)$ as in
Figure~\ref{fig:nodes}. For register $i$ denote its Pauli nodes by $I_i$.
In order, these sets are
\[
 \{1,2,3\},\quad\{1,4,5\},\quad\{1,6,7\},\quad\{2,4,6\},\quad\{3,5,7\}.
\]
At fixed $x_*$ let $G_i$ be the form from Lemma~\ref{lem:trace} at
width $m_i$, and set $k_i=\lceil(m_i+23)/24\rceil$. Take
\[
 A_i(t)=A(x_*)\prod_{j\in I_i}(1-t/j)^4,\qquad
 B_i(t)=B(x_*)\prod_{j\in\{1,\ldots,7\}\setminus I_i}(1-t/j)^3 .
\]
The numerator and denominator both have degree twelve. The selected
traces give
\[
 W(t)=\bigotimes_{i=1}^5\mathcal T_{G_i}(A_i(t),B_i(t)),\qquad
 W(0)=r(x_*)^{\otimes N},\qquad
 \deg W\le12\sum_i k_i\le N/2+115 .
\]
If a polynomial with this degree bound vanishes to order $U+17$ at
each node, its degree is at least $7(U+17)$ unless it is zero.
This proves that the stated Taylor data suffice for Hermite interpolation.

\subsection{Taylor series of the individual inverse images}
The trace is polynomial even where its summands meet. We also need
ordinary Taylor series for each summand, since the mask will act on
its individual tensor factors. The exponents four and three in $A_i$
and $B_i$ ensure the required local regularity.

The point at infinity of the chart $r$ has slope $-1/2$ and belongs
to neither special fibre. At a Pauli point $x_0$ over a node $j$
the equation $A(x)/B(x)=A_i(t)/B_i(t)$ has the local form
\[
 (x-x_0)^4 f(x)=(t-j)^4g(t),\qquad f(x_0)g(j)\ne0 .
\]
Taking fourth roots and inverting the local coordinate gives four
Taylor branches. The reciprocal equation at a face point gives
three branches by the same argument with cube roots. On these branches
the scalar coefficient multiplying $r(x)^{\otimes m_i}$ can be written
as
\[
 S_i(x)\bigl(B_i(t)/B(x)\bigr)^{k_i}
 \quad\text{or}\quad
 S_i(x)\bigl(A_i(t)/A(x)\bigr)^{k_i},
\]
respectively, using the form $S_i$ selected in the lemma.
The indicated denominators are units at their respective nodes.
There are at most $24^5$ products of branches at any node, independent
of $N$. Each product has exactly $6U$ Pauli and $8U$ face sites at the
node, even though the rays in a given register depend on the branch.
This proves Proposition~\ref{prop:balanced}.

\clearpage
\section{From Taylor data to a common stabilizer list}\label{sec:recovery}
\subsection{Interpolation on Boolean layers}
Fix a node and one product of branches from Appendix~\ref{sec:trace}.
Write its $i$th spinor as $v_i+\Delta_i(t)$ with $\Delta_i$ zero
at the node. Multiply $\Delta_i$ by an affine function $s_i(y)$
of $m$ bits, with $s_i(0)=1$. The scalar trace weights are unchanged.
Each displacement used in a Taylor coefficient costs at least one
order. Thus the coefficient of order $j$ has multilinear degree at
most $j$ in the bits, using $y_h^2=y_h$.

For $1\le a\le m$ the value of any vector-valued Boolean polynomial
$f$ of degree at most $m-a$ satisfies
\begin{equation}\label{eq:cubature}
 f(0)=\sum_{|y|\ge a}(-1)^{|y|-a}\binom{|y|-1}{a-1}f(y).
\end{equation}
Indeed the mean of a squarefree monomial of degree $j$ on layer $w$
is $\binom wj/\binom mj$. The mean of $f$ is therefore a polynomial
in $w$ of degree at most $m-a$. Lagrange interpolation at $a,\ldots,m$
gives weight $(-1)^{w-a}\binom mw\binom{w-1}{a-1}$ at layer $w$.
Dividing by the size of the layer gives \eqref{eq:cubature}.

\subsection{One list for all derivatives and all inputs}
Choose $N+1$ distinct rational $x_*$ outside the finite exceptional
set of Lemma~\ref{lem:trace}. For every sample, node and branch use
\eqref{eq:cubature} through order $U+16$. For each mask, group moving
sites by register and multiplier. Each group consists of copies of the
same spinor. With a fixed finite multiplier alphabet the number of
groups is at most a constant $K_0$, and each width $n_i$ is at most
$2N/7$. Insert a recursively obtained common list for each group and
evaluate its coefficient polynomials on the spinor series. All Taylor
orders share that list. The fixed Pauli sites cost one term. After
local Clifford rotations, all $f_F$ fixed face sites together cost
at most $C_F2^{p_F f_F}$ terms.

Recovering the Taylor coefficients by \eqref{eq:cubature} and then
$W(0)$ by Hermite interpolation produces each sample power.
Interpolate its coefficients in $x_*$ on the union of the sample lists.
A coefficient $P(x)$ of degree at most $N$ gives the homogeneous
coefficient $(D+2E)^NP(E/(D+2E))$. This is a polynomial and the
identity extends across $D+2E=0$ as well. The steps use finite
polynomial operations and Taylor expansions of algebraic functions
at algebraic points, so all coefficients can be obtained exactly.

\subsection{Applying the rate criterion}
In Lemma~\ref{lem:rec} take $\theta=2/7$ and $K_0$ as above.
Here $d=1399972$ and $L_n$ is the expected length of the common list.
Use the computational basis at initial widths and tensor with the
computational basis on any remainder. Use independent recursive calls
on the groups described above. Each term has
$\sum_i n_{\alpha i}=N-f_P-f_F$ and
$a_\alpha\le C_F2^{p_F f_F}$. Its normalized cost is at most
$C_F2^{-b f_P-(b-p_F)f_F}$. Summing over all choices gives the upper bound
\[
 (N+1)\cdot7\cdot24^5 C_F\,\E Z_b .
\]
For $N=14U$ as in Section~\ref{sec:generic-end}, $m$ is proportional
to $N$, so the estimate in Appendix~\ref{sec:density} makes this at most
$2^{-\epsilon N}$ for some $\epsilon>0$ and all sufficiently large $N$.
This proves the required strict rate. The fixed cost of the
finitely many initial widths is absorbed by $C_2$ in Theorem~\ref{main:q}.
\clearpage
\section{Bounding the expected mask sum}\label{sec:density}

Three features of the layout address different parts of the sum $Z_b$.
Singletons fix sites even when almost every bit is marked. Rows with many
slots offset the entropy of very sparse masks. Between these extremes,
pairing bits from different populations makes the log cost concave in
the difference of the two marked fractions. This is why only one
continuous variable will remain in the final estimate. Write
\[
 b=0.39,\quad p_F=0.37097,\quad q=2^{-b},\quad c=1-2^{p_F-b},\quad
 \eta=1/50000 .
\]
Take $m=100000\ell$, $U=(1-\eta)m=99998\ell$, $a=\ell$ for a positive integer $\ell$.
Then $m-a\ge U+16$ for $\ell\ge16$. A row on $k$ slots has multiplier one
minus the sum of their bits, with multiplicity. A row fixes its site when
exactly one slot is marked.

\subsection{The layout}
Split the mask variables into sets $A,B$ of sizes $2m/5,3m/5$.
Write $u,v$ for their marked fractions. Put
\[
 x=(2u+3v)/5,\quad t=u-v,\qquad
 u=x+3t/5,\quad v=x-2t/5,\quad w=(2u+5v)/7=x-4t/35 .
\]
The layout has three independent Pauli pools.
\begin{enumerate}
\item Use one singleton for each $A$ variable except a uniform subset of
$6\eta m$ variables.
\item Shuffle ten labelled copies of each $A$ variable and, independently,
ten of each $B$ variable. Deal $4m$ pairs of type $AB$ and $m$ of type $BB$.
\item Shuffle three copies of each $A$ variable together with five copies
of each $B$ variable, then deal $3m/5$ rows of seven. The marked fraction
in this shuffle is $w$.
\end{enumerate}
This uses exactly $6U$ Pauli sites. On the face sites sample every slot
uniformly with replacement from all $m$ variables. The following row
counts are in units of $m$.
\[
\begin{array}{c|rrrr|c}
\text{arity}&1&6&20&41&\min(K,100000)\\ \hline
\text{density}&0.22&1.87&3.54&0.63&1.739
\end{array}
\]
Draw $K$ independently for each row in the last column with
$\Pr(K=k)=44/[k(k-1)]$ for $k\ge45$. Use multiplier one on spare sites.
The total density $7.999$ is below $8U/m$. The largest possible arity
is independent of $m$.

To estimate the contribution from the tail of $K$, write $y=1-x$,
$H(x)=-x\ln x-y\ln y$, and $A_k(x)=kxy^{k-1}$.
For retained masks $x\ge10^{-5}$, the sequence $A_k(x)$ is decreasing
from $k=100000$ onwards. Capping therefore preserves at least the hit
probability
\[
 \E A_K(x)=44x\sum_{j\ge44}\frac{y^j}j
          =44x\left(-\ln x-\sum_{j=1}^{43}\frac{y^j}j\right).
\]
An independent face row with hit probability $P$ costs $1-cP$ in
expectation. Since $1.739\cdot44c>1$, the bound $\ln(1-z)\le-z$
cancels the term $-x\ln x$ in $H(x)$. Let $\rho_k$ denote the four
fixed densities in the table. The total of $H(x)$ and the face log costs
per variable is at most
\begin{equation}\label{eq:faceenvelope}
 F(x)=-y\ln y+x\sum_{j=1}^{43}y^j/j+
                 \sum_{k\in\{1,6,20,41\}}\rho_k\ln(1-c A_k(x)).
\end{equation}

\clearpage
\subsection{Conditioning a shuffle}

Let $V,W,U_0\in[q,1/q]$ be positive trial odds multipliers. For one
stream of $n$ slots with marked fraction $z$, generate independent marks
with odds $Vz/(1-z)$ and condition on exactly $nz$ marks. All subsets
of that size are equally likely. The probability of the condition is at
least
\[
 (n+1)^{-1} V^{nz}(1-z+Vz)^{-n},
\]
by comparison to the binomial mode at probability $z$. Endpoints follow
by continuity. To upper bound the conditional expectation of a nonnegative
product we may drop the condition in the numerator. Multiplication by the
inverse probability cancels all slot normalizations. Thus an unmarked
slot has weight $1-z$, a marked slot has weight $Vz$, and a row of weight
one receives the additional factor $q$.

For the pair and seven-slot shuffles the resulting polynomials are
\begin{align*}
 P&=(1-u)(1-v)+qVu(1-v)+qWv(1-u)+VWuv,\\
 R&=(1-v)^2+2qWv(1-v)+W^2v^2,\\
 S&=(1-w+U_0 w)^7-7(1-q)U_0w(1-w)^6 .
\end{align*}
The singleton cost before omissions is $q^{2mu/5}$. The expected cost multiplier
from the omitted subset is at most $(1+(1/q-1)u)^{6\eta m}$ by the
elementary symmetric mean inequality. Put
\begin{align}
 g(x,t)={}&4\ln P+\ln R+\tfrac35\ln S-4u\ln V-6v\ln W
                         -\tfrac{21}5 w\ln U_0 \notag\\
          &+\tfrac25u\ln q+6\eta(1/q-1)u,\label{eq:pair-cost}\\
 G(x,t)={}&g(x,t)-\tfrac25 D(u\Vert x)-\tfrac35D(v\Vert x), \label{eq:profile}
\end{align}
where $D(z\Vert x)=z\ln(z/x)+(1-z)\ln((1-z)/(1-x))$.
The number of masks at this profile is at most
$\exp(m[2H(u)+3H(v)]/5)$. Subtracting $H(x)$ from this entropy
gives exactly the two negative divergences. Consequently the contribution
of a profile to $\E Z_b$ is bounded by
\begin{equation}\label{eq:profile-total}
 (4m+1)(6m+1)(21m/5+1)\exp\{m[F(x)+G(x,t)]\}.
\end{equation}
The trial parameters are used only for the proof. They may be chosen
separately for each total density $x$.

\subsection{Eliminating the difference of the two densities}
For a fixed total fraction $x$, the two remaining fractions are determined
by $t=u-v$. A quadratic upper bound in $t$ allows us to use a trial
point instead of locating the maximum. The negative curvature below
comes from the entropy of splitting a mask between the two groups.

\begin{lemma}[Curvature at fixed total density]\label{lem:curve}
Fix $0<x<1$ and $V,W,U_0\in[q,1/q]$. At every $t$ for which
$0<u,v<1$ one has
\[
 \dt^2g\le0,\qquad \dt^2G\le-\frac{12}{125x(1-x)} .
\]
For every feasible $t$ and every interior trial point $t_0$,
\begin{equation}\label{eq:envelope}
 G(x,t)\le G(x,t_0)+\frac{125}{24}x(1-x)(\dt G(x,t_0))^2 .
\end{equation}
\end{lemma}
\begin{proof}
Put $D_0=1-q(V+W)+VW$. Then $D_0/P\ge1-q^2$.
At $(u,v)=(0,0)$ this follows from $(V-q)(W-q)\ge0$.
At $(1,1)$ divide by $VW$ and use the same argument for $1/V,1/W$.
The other two corner values of $P$ are at most one, so bilinearity
suffices. Hence $4\dt^2\ln P\le-48(1-q^2)/25$.
Similarly $R\ge qW$ since the three Bernstein coefficients
$1,qW,W^2$ are at least $qW$. Therefore
\[
 \dt^2\ln R\le\tfrac8{25}(1-2qW+W^2)/(qW)
          \le\tfrac8{25}(q^{-2}-1).
\]
For $h=1-w+U_0w$ we have $S\ge qh^7$ and
\[
 S''(w)=42(U_0-1)^2h^5+42(1-q)U_0(1-w)^4(2-7w).
\]
The ratio $|U_0-1|/h$ is at most $1/q-1$, and
$(1-w)^4/h^7\le1$ by differentiation, since $U_0\ge q>3/7$.
Thus $(\ln S)''(w)\le42(1/q-1)^2/q+84(1-q)/q^2<40$.
As $\dt w=-4/35$, the sum of the three upper bounds is at most
\[
 -\tfrac{48}{25}(1-q^2)+\tfrac8{25}(q^{-2}-1)
            +\tfrac35(4/35)^2\,40<0 .
\]

For the divergences, both $u(1-u)$ and $v(1-v)$ are at most
$5x(1-x)/2$ by concavity of $x(1-x)$. The squared slopes of $u,v$
have weighted mean $6/25$. The second derivative of $D(z\Vert x)$
in $z$ is $1/[z(1-z)]$, which gives the bound for $G$.
Maximizing the resulting tangent quadratic proves \eqref{eq:envelope},
including the endpoints by continuity.
\end{proof}

\subsection{The scalar certificate}\label{sec:scalar}
The remaining check uses explicit polynomials. On an interval with
midpoint $z$ put $Y=1-z$, $Z=1-2z$ and choose
\[
\begin{aligned}
 \lambda_0&=-1/5+Y^{20}/2+z^2Y/4,&
 U_0&=1+(1-7z)Y^5(25+6Y^{20})/100,\\
 V&=(198+46Z+9Z^2+9Z^3)/200,&
 W&=(201+48Z+6Z^2+7Z^3)/200 .
\end{aligned}
\]
Keep these values fixed and take $t_0=\lambda_0 x(1-x)$.
Write $B(x)$ for $F(x)$ plus the right side of \eqref{eq:envelope}.
The finite check is
\begin{equation}\label{eq:small-check}
       B(x)<-10^{-4}x\qquad(10^{-5}\le x\le0.99).
\end{equation}
We bisect this interval and certify $75$ subintervals
using $112$-bit ball arithmetic~\cite{arb}.
On each subinterval $[a_0,a_1]$ with midpoint $z$ and radius $r$, we use the upper bound
\[ 
B(z)+r|B'(z)|+r^2\sup_{[a_0,a_1]} |B''|/2<-10^{-4}a_1 .
\]
We obtain the four constants by rational arithmetic, check
$|\lambda_0|<1$ and $q<V,W,U_0<1/q$, and evaluate the Taylor coefficients
with outward rounding. In evaluating
the logarithms, $u/x=1+3\lambda_0(1-x)/5$ and
$(1-u)/(1-x)=1-3\lambda_0 x/5$, with analogous formulas for $v$.
For $x\ge0.99$ retain only singleton discounts. At least
$(0.39-6\eta)m$ of these sites are fixed, since at most $0.01m$
coordinates are unmarked. The natural log cost per variable including
entropy is at most $H(0.99)+(0.39-6\eta)\ln q<-0.04$.

Summing \eqref{eq:profile-total} over at most $(m+1)^2$ profiles
gives
\[
 \E Z_b\le\operatorname{poly}(m)\exp(-10^{-9}m).
\]
\clearpage
\section{A short substitution for face states}\label{sec:face}

A fixed face site in \eqref{eq:Z} costs less than a moving qubit.
To see the source of the saving, encode a pair of face states in
two dimensions using the embedding of Bevins~\cite{bevins}. Three
directions in this space map to stabilizers. A word identity for
sixteen encoded pairs can be reused to add fourteen pairs in each
step. We give the matrix producing that identity below.

\begin{proposition}[Face-state powers]\label{prop:face}
For the face state $F$ with Bloch vector $(1,1,1)/\sqrt3$, there is
a constant $C_F$ such that a deterministic stabilizer expansion of
$F^{\otimes n}$ has length at most $C_F\,1339^{n/28}$ for every
integer $n\ge1$. Hence $\gamma_2(F)\le(\log_2 1339)/28<0.37097$.
\end{proposition}
\begin{proof}
Use letters $a=(1,0)^\top$, $b=(0,1)^\top$, $c=a+b$,
$z=e^{i\pi/3}$ and $v=a+zb$. Under the linear map
\[
 \iota(a)=(i,i,i,-i)^\top,\quad
 \iota(b)=(1-i,0,0,1+i)^\top,\quad \iota(c)=(1,i,i,1)^\top
\]
each letter is proportional to a stabilizer. Direct substitution gives
$\iota(v)\propto(1,(1+i)/(1+\sqrt3))^{\otimes2}$, the desired pair.
Juxtaposition below denotes tensor product. For a word $w$ on two
letters put $[w]=w+w'$ where $w'$ interchanges those letters.
Write $A=a^4,B=b^4,C=c^4$ for constant words. Form the matrix
\[
\setlength{\arraycolsep}{4pt}
\mathcal M=\begin{pmatrix}
[acac]&-z[abba]+(2z-1)B&(1-z)[bbcc]\\
[aabb]+(z-2)A&-z[bcbc]&(1-z)[acca]+(2z-1)C\\
-[bccb]+(2-z)B+(1+z)C&z[aacc]+(1-2z)A&(z-1)[abab]
\end{pmatrix}.
\]
Let $T=\mathcal M^\top$, $n_0=(1,1,-1)^\top$,
$r=(1,z,0)^\top$, $e=(-z,1,1-z)$ and
$\pi(x,y,t)=(x+t,y+t)^\top$. Expanding $c=a+b$ on the sixteen
binary coordinates gives
\[
 T n_0=N n_0,\quad e T=D e,\quad
 \pi T r=v^{\otimes4}\otimes v,\qquad
 N=(z-1)(A+B)-zC,\quad D=A-zB+C .
\]
The matrix acts on the nested spaces
$\C n_0\subset\ker e\subset\C^3$ with diagonal entries
$N,v^{\otimes4},D$ in an adapted basis. Indeed $\ker\pi=\C n_0$,
$r\in\ker e$ and $\pi r=v$. Taking the trace of four copies, with
entries multiplied on disjoint sets of sites, gives
\[
 v^{\otimes16}=\tr(T^4)-N^{\otimes4}-D^{\otimes4}.
\]
The counts of all words and of constant words in each entry of
$\mathcal M$ are respectively
$M=\left(\begin{smallmatrix}2&3&2\\3&2&3\\4&3&2\end{smallmatrix}\right)$
and $M-2J$, with $J$ the all-ones matrix. The all-constant paths
and both subtractions use the same $3^4$ words. Thus the length is at most
\[
 \tr(M^4)-\tr((M-2J)^4)+3^4=3944-8+81=4017.
\]

To reuse the identity, write it as $aA'+bB'+cC'$ at one site.
Comparing the two coordinates gives $A'+C'=v^{\otimes15}$,
$B'+C'=zv^{\otimes15}$. The linear map
\[
 a\mapsto C',\qquad b\mapsto(1-z)A',\qquad c\mapsto-zB'
\]
therefore sends $v$ to $v^{\otimes15}$. The map
$a\mapsto b,\ b\mapsto-c,\ c\mapsto-a$ fixes $v$ after division by
$-z$. Composing with its three normalized rotations gives three
implementations whose costs on any one letter sum to at most $4017$.
Use the cheapest rotation for the whole current list at the selected
site. Each step adds fourteen letters at cost at most $1339$ per
old term on average. Start with a single $v$ and use direct expansions
on fewer than $28$ remaining physical qubits.
\end{proof}

\clearpage
\section{Sharing the parabola correction}\label{sec:transfer}
The five-term identity \eqref{eq:square} corrects three line centers
independently in each square. A phase change at a center preserves
the cost of its line. We will let an auxiliary matrix track three
possible phase choices, so that successive squares can use the same
correction. The entries of the matrix $K$ below count stabilizer
summands for transitions between choices.

For $\xi^3=1$, let $L^\xi$ be the sum of the three indicators of
$\ell_{ij}$ with their midpoints multiplied by $\xi$. Each modified
line remains a stabilizer, since its amplitude in coordinate $c$
is the quadratic phase $\xi^{1-c^2}$. Write $L=L^1$.

\begin{proposition}[Joint expansion of neutral pairs]\label{prop:transfer}
For $D$ as in Section~\ref{sec:para}, let $e=(1,1,0)$,
$r=(1,0,1)^\top$ and
\[
 K=\begin{pmatrix}3&1&1\\1&3&0\\1&2&3\end{pmatrix}.
\]
For every integer $m\ge1$, the state $D^{\otimes2m}$ on $4m$ qutrits
admits a stabilizer decomposition of length at most $eK^m r$.
Consequently $\chi_3(D^{\otimes j})=O(2.184^j)$ as $j\to\infty$.
\end{proposition}
\begin{proof}
Use elementary matrices with indices $0,1,2$. For
$a=\omega-1,\ b=\omega^2-1$ define
\[
 B_1=-aE_{01}-bE_{20},\quad
 B_\omega=a(E_{10}+E_{21}),\quad
 B_{\omega^2}=b(E_{02}+E_{21}).
\]
On one square put
\[
 M=\operatorname{diag}(L,L^\omega,L^{\omega^2})+
             \tfrac13\sum_{h=0}^2\omega^{-2h}Q_h B_{\omega^{2h}} .
\]
We claim $X^{\otimes m}=eM_1\cdots M_m r$, where the factors act on
disjoint physical sites. The reason is the same as for the face state.
The desired tensor is the scalar action on a one-dimensional quotient.

In detail let $n=(-1,1,\omega)^\top$. Off the plane $M=XI$.
On the plane the coefficient of $\omega^{hq}$ in $M$ is
$\omega^{-2h}C_{\omega^{2h}}/3$, where
$C_s=\operatorname{diag}(1,\omega,\omega^2)+B_s$.
Multiplication gives
\[
\begin{array}{c|ccc}
 s&1&\omega&\omega^2\\ \hline
 C_s r&r&\omega r+a n&\omega^2 r\\
 C_s n&\omega n&n&\omega n
\end{array}
\]
Thus $M$ preserves $\C n$ and $Mr=Xr$ modulo this line, since all
three Fourier coefficients of $\ind_{q=0}$ equal $1/3$. The claim
follows from $en=0$ and $er=1$.

Expanding the matrix product lists stabilizers. Counting the three
lines in each diagonal entry and the individual phases elsewhere gives
$K$. The first five lengths are $5,24,114,541,2571$. The Perron root
is $3+\lambda$ with $\lambda$ the positive root of
$\lambda^3-2\lambda-2=0$. Substitution gives $\sqrt{3+\lambda}<2.184$.
One leftover $D$ costs three points.
\end{proof}

\clearpage
\section{The distribution of ternary checks}\label{sec:checks}
The two costs in \eqref{eq:means} come from distinct kinds of
averaging. Independent offsets control the number of accepted sum
labels. Opposite columns control how many pairs each character converts.
We first describe the operations explicitly.

\subsection{Action of a character}
For $b$ active pairs with signs $e_i\in\{1,-1\}$, choose
columns $v_i\in\F_3^k$ and offsets $c_j\in\mathbb Z/9\mathbb Z$.
Take integer lifts of the offsets and put
\[
 t_j=\sum_i\sigma(v_{ji})e_i\sigma(s_i)-c_j,\qquad
 L_j=t_j\bmod3,\qquad K_j=(t_j-\sigma(L_j))/3\bmod3 .
\]
Changing a lift by nine does not affect either digit.
Equation~\eqref{eq:carry} follows by summing the characters of $K$.
In its residual term enumerate all assignments of the $s_i$
satisfying $t_j\in\{-1,0,1\}\bmod9$ in every row. For each fixed
sum, the remaining phase in $d_i$ is quadratic. Such a phase on
an affine support is a stabilizer, obtained by a diagonal Clifford
on a uniform superposition of the free coordinates.

For $h\ne0$ the character phase is
$\zeta^{\sum_j\sigma(h_j)(t_j-\sigma(L_j))}$. In the product with $P$,
the coefficient of $e_i\sigma(s_i)$ in the ninth-root exponent becomes
\[
 1+\sum_j\sigma(h_j)\sigma(v_{ji}).
\]
A multiple of three contributes only a Pauli phase. The pair becomes
neutral exactly when $h\cdot v_i=-1$ in $\F_3$ and otherwise remains
active with a possibly changed sign. For each $h_j\ne0$, supply
$\zeta^{-\sigma(h_j)\sigma(L_j)}$ by adding one $T_3$ and postselecting
its coordinate to equal $-h_jL_j$. This is an affine constraint over
$\F_3$ and maps any stabilizer to a scalar multiple of a stabilizer
or zero. The constant offset phase is absorbed into the coefficient.

\subsection{Choosing the columns}
Let $b=4k+2p'$ with positive integers $k,p'$. For each row include
two copies of its unit column and two of its negative. For the
remaining $2p'$ columns take both signs of each column of a random
$k\times p'$ Toeplitz matrix $G$ with independent uniform ternary
diagonals. Choose all $c_j$ independently and uniformly modulo nine,
independently of $G$.

For fixed $h\ne0$, $h^\top G$ is uniform on $\F_3^{p'}$.
If $i$ is the first nonzero index of $h$, column $j$ uses the diagonal
with index $j-i$, which is new and has a nonzero coefficient. All
other contributing diagonal indices are smaller. Exposing these
diagonals in increasing order proves the assertion.
Each opposite column pair therefore contributes expected factor
$(1+2r)/3$ independently, with $r=A/x^2$. The dedicated columns
and new singles contribute $(xr^2)^{|h|}$, where $|h|$ counts nonzero
digits. Summing these factors and including the zero message for an
upper bound gives $C$ in \eqref{eq:means}.

\clearpage
\subsection{Counting the residual terms}
Fix the labels on all columns from $G$ and their negatives.
The offset in each row is still uniform. Absorb the signs of the
four dedicated columns and the input signs into four signed digits.
Their sum must be within one of the offset modulo nine.
Each complete coordinate line among the surviving assignments
replaces three fixed-label terms by one active pair. For example,
at offset zero the three assignments $(-,0,0,0)$, $(0,0,0,0)$ and
$(+,0,0,0)$ can be treated together. Disjointness ensures that no
assignment is counted twice.

The following table uses a star for the free digit. Negate all
digits for negative offsets and use no lines at $\pm4$.
\begin{center}
\small
\begin{tabular}{cl}
\toprule
Offset&Lines in four digits\\ \midrule
0&\texttt{*000 *0+- 0+*- +*0- 0*-+ *-0+ -0*+}\\
 &\texttt{0-+* +0-* +-*0 *+-0 -*+0 -+0*}\\
1&\texttt{*00+ 00+* +0*0 *+00 *++- ++-* -+*+ *-++}\\
2&\texttt{*0++ 0+*+ +*0+ *++0}\\
3&\texttt{*+++}\\
\bottomrule
\end{tabular}
\end{center}

Each of the $3^4$ tuples passes for three offsets. There are
$13+2(8+4+1)=39$ lines over all nine offsets and each saves
$3-x^2$. Thus the mean local cost and the saving factor are
\[
 \frac{243-39(3-x^2)}9=3^3 J,\qquad J=1-(3-x^2)39/243.
\]
Take Cartesian products of the selected lines and uncovered points over
the rows. By independence the expected cost is at most
$3^{2p'}(3^3J)^k$ after summing over the fixed assignments.
Division by $x^{2b}$ gives $R$ in \eqref{eq:means}. Expanding every
assignment separately gives the same formula with $J=1$.

\subsection{Termination and expected length}
At every call combine singles into active pairs whenever possible.
If there are at least $b$ active pairs, sample a fresh rule and apply it
to $b$ of them. Store neutral pairs for joint expansion at a leaf.
For a term with $a$ active pairs, $s$ singles and $d$ neutral pairs
write $w=x^{2a+s}A^d$. Combining singles preserves both $w$ and
$2a+s$. A residual term returns at most $k<b$ active pairs in the
processed block. A character with $j>0$ nonzero digits neutralizes at
least $2j$ pairs and adds $j$ singles. In each case $2a+s$ strictly
decreases. Termination therefore holds for every draw.

A leaf has $a<b$ and $s\le1$. A direct expansion of the active
remainder and a joint list for the neutral pairs cost at most $C_0w$
for a constant $C_0$. If $R+C\le1$, the conditional expectation
of the sum of child weights is at most $w$. Lemma~\ref{lem:finite},
with height $2a+s$, bounds the expected root length by $C_0 x^n$.

\clearpage
\subsection{Two finite choices of parameters}\label{sec:parameter}
At fixed $A,x,J$, multiplying $(b,k,p')$ by an integer $s$ raises
both expressions in \eqref{eq:means} to their $s$th powers. Thus it
suffices to give a small triple for which $R$ and $C$ are each
strictly below one. Scaling uses one matrix at the larger dimensions.
\begin{center}
\small
\begin{tabular}{@{}lcccc@{}}
\toprule
Neutral expansion & $A$ & Residual rule & Physical sites per call & Exponent\\
\midrule
Five terms for two pairs & $2.237$ & Fix all labels & $9728$ & $<0.474$\\
Shared corrections & $2.184$ & Retain lines & $19448$ & $<0.471$\\
\bottomrule
\end{tabular}
\end{center}

For the first choice, equation~\eqref{eq:square} permits $A=2.237>\sqrt5$, including a
constant factor for an odd leftover pair. Take $x=1.683$ and $J=1$.
For $(b,k,p')=(38,2,15)$, direct rational substitution gives
\[
 R<0.987,\qquad C<0.998,\qquad
 0.987^{128}+0.998^{128}<1 .
\]
Using $s=128$ gives a block of $2\cdot38\cdot128=9728$ physical
sites. The preceding induction and $x^{1000}<3^{474}$ prove the
exponent bound $0.474$.

For the second choice, Proposition~\ref{prop:transfer} permits $A=2.184$. Take $x=1.6777$
and $J=1-(3-x^2)39/243$. At $(b,k,p')=(442,25,171)$ the comparisons are
\[
 (3/x^2)^{442}(J/3)^{25}<0.968,\qquad
 ((1+2r)/3)^{171}(1+2xr^2)^{25}<0.968 .
\]
Now $2(0.968)^{22}<1$. Take $s=22$, so each call acts on
$2\cdot442\cdot22=19448$ physical sites. The Toeplitz matrix has
size $550\times3762$ and uses $4311$ random diagonals along with
$550$ independent offsets. This gives the rule in Theorem~\ref{main:t}.

The neighboring choices in Figure~\ref{fig:costs} show how reducing
one contribution can increase the sum. Keeping $b=9724$ fixed, increasing $k$
by one removes two opposite column pairs from the random matrix.
Thus $R$ is multiplied by $J/3$, whereas $C$ is multiplied by
$(1+2xr^2)/((1+2r)/3)^2$. Substitution in \eqref{eq:means}
gives the following values, rounded to six decimal places.
\begin{center}
\small
\begin{tabular}{rrrrr}
\toprule
$k$ & $p'$ & $R$ & $C$ & $R+C$\\
\midrule
$549$ & $3764$ & $1.394843$ & $0.116684$ & $1.511527$\\
$550$ & $3762$ & $0.451119$ & $0.487049$ & $0.938168$\\
$551$ & $3760$ & $0.145900$ & $2.032985$ & $2.178886$\\
\bottomrule
\end{tabular}
\end{center}

In either case a fixed rule with total relative cost less than one
exists by averaging. The signs of the inputs only relabel the residual
digits and do not change either cost. Thus finite enumeration can
also select a rule that works at every call. The estimates above
are checks of the averages. No particular large matrix was selected.

\clearpage
\section{Proofs for parity-even qutrits}\label{app:norrell}
\subsection{A Fourier expansion of a quadratic constraint}
The Norrell state lets us avoid the carrying operation altogether.
We can impose a linear code directly on the values of a quadratic
form. The code dimension balances the cost of the character sum
against the remaining powers in the correction terms.

\begin{proof}[Proof of Proposition~\ref{prop:norrell}]
For $Q(s,t)=s^2+t^2$ let $F_j=\ind_{Q=j}$ and $U=F_2=N^{\otimes2}$.
Here $F_0$ is a point and $F_1(s,t)=U(s+t,s-t)$. For a linear code
$C\subseteq\F_3^m$ of dimension $k$, Fourier inversion gives
\[
 U^{\otimes m}=3^{k-m}\sum_{a\in C^\perp}\omega^{\sum_i a_i(Q_i-2)}
              -\sum_{c\in C\setminus\{0\}}\bigotimes_i F_{2+c_i}.
\]
The first sum with its prefactor is the indicator that $(Q_i-2)_{i=1}^m\in C$. It costs
$D=3^{m-k}$ stabilizers. In the second sum we count remaining copies
of $U$ up to Clifford equivalence.

Write $m=2L+e$ with $e\in\{0,1\}$. Use $L$ opposite column pairs and
$e$ extra columns for a generator. Take the first $k\le L$ pairs to be
signed units, and draw each remaining pair direction and extra column
independently and uniformly. Every nonzero message reduces the number
of copies by at least one. A nonzero evaluation on a pair removes one
copy. On an extra column only the value $1$ removes one.

We prove the bound $6y^m$ at width $2m$ by induction from $m=0$.
For a fixed nonzero message the mean weight ratios of a random pair
and a single column are $h=(1+2/y)/3$ and $j=(2+1/y)/3$.
Summing the systematic factors over nonzero messages gives
$(1+2/y)^k-1$. The expected length is therefore at most
\[
 D+6y^m3^k h^L j^e
   =D+6y^{2m}(3j/y)^e/D ,
 \qquad 9h=y^2.
\]
Let $c=\max(1,3j/y)<9/8$ and $z=\sqrt{6c}\,y^m$.
If $z\ge3^m$, use the direct $3^m$ terms. Otherwise $z\ge3^{m-L}$
since $y>\sqrt3$. Choose the nearest admissible $D$ on a logarithmic
scale. Then $D/z$ lies between $1/\sqrt3$ and $\sqrt3$, and the bound
is at most $\sqrt{6c}(\sqrt3+1/\sqrt3)y^m\le6y^m$.
Enumeration minimizing the sum of child weights fixes a code at each
width. A leftover site costs two terms and $12/\sqrt y<8$.
\end{proof}

\clearpage
\subsection{Eliminating entire multiplicity classes}\label{app:even}
We now describe the common list for $V_+$. Word coefficients in
a tensor power depend only on how often each letter occurs.
Expanding suitable auxiliary cubics lets us remove the largest
classes at a cost of $3^{24}$ terms for each matched class.

\begin{proof}[Proof of Proposition~\ref{prop:even}]
In coordinates $(a,b)$ take $u_0=(1,0)$ and $u_z=(1,z)$ for
$z=1,\omega,\omega^2$, in that order. These are stabilizers, by the
quadratic phases $z^{s^2}$. Their cubes form a basis of $\Sym^3(V_+)$.
If $f_i$ is the amplitude at a string with $i$ nonzero digits, the
basis coefficients are
\[
 p_0=f_0-f_3,\qquad p_z=(f_3+z^{-1}f_1+zf_2)/3 .
\]
In the $24$th tensor power of this cubic, all words of histogram $h$
have coefficient $p^h=\prod_i p_i^{h_i}$.

For each anchor $u$ take its cyclic successor $d$ and rescale the
three other nodes into the form $d+t u$. For a multiset of three
of these slopes form the sum of three product stabilizers, using
$d+t_i u$ in position $i$ and $u$ in the other two positions in
summand $i$. This gives a symmetric cubic
\[
 Q=d\otimes u\otimes u+u\otimes d\otimes u+
 u\otimes u\otimes d+(t_1+t_2+t_3)u^{\otimes3}.
\]
Let $q_Q$ be its coefficients. Use the forty indexed cubics as
columns of the matrix $(q_Q^h)_{h,Q}$. A nonsingular minor selects
histograms on which one can solve $\sum_Q c_Qq_Q^h=p^h$ exactly,
using only its columns. Emit $c_Q Q^{\otimes24}$ for those columns
and the residual coefficient on each word of an unselected histogram.
This covers in particular every cube of a common input.

The following finite check specifies the minor. Reduce modulo $1009$
with $\omega\mapsto374$. Order multisets lexicographically by the
original order of nonanchor nodes. Process rows with
$M_h=24!/\prod_i h_i!>3^{24}$ by decreasing $M_h$, breaking ties
lexicographically. Keep independent rows and take the first available
nonzero pivot after eliminating prior pivots in acquisition order.
The minor has order $36$, the determinant in acquisition order is $656$
modulo $1009$, and the sum of the selected $M_h$ is $46046980279872$.
All denominators survive reduction. The minor is therefore invertible
over $\mathbb Q(\omega)$ and the list length is
\[
 4^{24}-46046980279872+36\cdot3^{24}=245595459744100 .
\]
Tensor complete blocks and expand fewer than $72$ remaining sites
in the computational basis.
\end{proof}


\end{document}